\documentclass[twocolumn, twocolappendix]{aastex701}

\usepackage{amssymb}
\usepackage{amsmath}
\usepackage{esint}
\usepackage{mathtools}
\usepackage{graphicx}
\usepackage{natbib}
\usepackage{url}
\usepackage{paralist}
\usepackage{epsfig}
\usepackage{bbm}
\usepackage{hyperref}
\usepackage[T1]{fontenc}

\newcommand{\alf}{Alfv$\acute{\text{e}}$n }

\newcommand\bb[1]{\mbox{\boldmath{$#1$}}}

\newcommand\bcdot{\,\bb{\cdot}\,}

\defcitealias{Shakura1973}{SS73}
\defcitealias{Novikov1973}{NT73}
\defcitealias{Liska2024}{L24}

\received{2026 December 4}

\shorttitle{Corona-Dominated Thin Disk}
\shortauthors{C.~J.~Bambic \& M.~T.~P.~Liska}

\newcommand{\CRA}{Center for Relativistic Astrophysics and School of Physics, Georgia Institute of Technology, Atlanta, GA 30332, USA}

\begin{document}

\title{Formation of a Corona-Dominated Thin Disk in a Two-temperature General Relativistic Radiation Magnetohydrodynamics Simulation}

\author[0000-0001-5320-9578]{Christopher~J.~Bambic}
\affiliation{\CRA}
\email{cbambic3@gatech.edu}
\author[0000-0003-4475-9345]{Matthew~T.~P.~Liska}
\affiliation{\CRA}
\email{mliska3@gatech.edu}

\begin{abstract}

We use an extreme-resolution global two-temperature general relativistic radiation magnetohydrodynamics (GRRMHD) simulation to resolve the formation of a geometrically thin ($H/R \sim 10^{-2}$) accretion disk out of a hot coronal flow at $\approx$0.5\% of the Eddington limit. Using time-dependent opacities and Coulomb coupling coefficients implemented within the GPU-accelerated GRRMHD code \textit{H-AMR}, we gradually increase the mass-accretion rate $\dot{M}$ of a hot (ion temperature $T_i \gtrsim 10^{11}$ K) inflow until efficient Coulomb coupling between ions and electrons enables a cold ($T_i \lesssim 10^7$ K) accretion disk to condense out of the hot flow at $\dot{M}/\dot{M}_{\rm Edd} \approx 5 \times 10^{-3}$. The resulting thin disk is magnetically supported and feeds a ``multiphase'' corona, which consists of colder one-temperature plasma interwoven with a hot, two-temperature flow. This disk launches a powerful jet, with normalized $\phi_{\rm BH} \approx 25$. The disk is not in the magnetically arrested disk (MAD) state, and we find no evidence of flux eruptions. The non-jetted emission rate as a function of radius is consistent with the Novikov-Thorne theory, except for significantly enhanced emission within 3 gravitational radii. We estimate that ${\approx} 87$\% of the non-jetted emission could be attributed to a hard X-ray corona. With a luminosity of 0.5\% of the Eddington limit, a persistent radio jet, cold disk material within a few gravitational radii of the black hole, and likely, a corona-dominated spectrum, this simulation shares key features with observed hard state X-ray binaries.

\end{abstract}


\section{Introduction} \label{sec:introduction}

The dramatic brightening of low-mass black hole X-ray binaries (XRBs) by ${\gtrsim} 8$ orders of magnitude from initial detection to peak luminosity at ${\sim}10$\% of the Eddington luminosity $L_{\rm Edd}$ is often attributed to a significant increase in the mass-accretion $\dot{M}$ rate onto a solar mass ($M_{\rm BH} {\sim} 10 M_{\odot}$) black hole \citep{Tanaka1996, Remillard2006, Belloni2010, Kalemci2022}. At luminosities $L/L_{\rm Edd}~{\gtrsim}~10^{-3}$, standard theory predicts that XRBs should enter a ``soft'' state, with a thermal X-ray spectrum that is well described by the thin-disk model of \citeauthor{Shakura1973} (\citeyear{Shakura1973}; hereafter, \citetalias{Shakura1973}) and for relativistic disks, \citeauthor{Novikov1973} (\citeyear{Novikov1973}; hereafter, \citetalias{Novikov1973}). Instead, most XRBs evolve through a luminous ``hard'' state, with spectra dominated by X-ray continuum emission that is well-described by a powerlaw with photon index $\Gamma \approx 1.5$--$1.8$ \citep{Zdziarski2004, Done2007} extending to cut-off energies $E_{\rm cut} \approx \rm{few} \times 100 \: \rm{keV}$ \citep{Grove1998}. 

This hard X-ray emission is thought to emerge from a mysterious, radiatively compact, and likely hot (electron temperature $T_e \gtrsim 5 \times 10^8$ K) ``corona'' \citep{Liang1977, BisnovatyiKogan1977} formed close to the black hole (within 10 gravitational radii, $R_g \equiv G M_{\rm BH}/c^2$; \cite{Reis2013}). Despite decades of research following the first detection of hard X-ray emission in the black hole XRB Cygnus X-1 \citep{Bowyer1965}, the structure or ``geometry'' and heating mechanisms of hard state XRB coronae remain an open problem \citep{Marcel2026}. Two key observational clues hint at the origin of coronae. First, above $L/L_{\rm Edd} \gtrsim 10^{-3}$, hard state sources gradually soften with increasing luminosity \citep{Wu2008, Belloni2010} while the cut-off energy decreases \citep{Motta2009}. Second, hard state XRBs often host compact radio jets \citep{Fender2001, Fender2006}, which are likely powered via spinning black holes threaded by magnetic fields with net-poloidal magnetic flux \citep{Blandford1977}.

The first clue motivates the truncated disk model of \cite{Esin1997}, which formalizes the original corona model proposed by \cite{Thorne1975}. In the model, a geometrically thin \citetalias{Shakura1973}-type disk evaporates at some truncation radius $r_T \gtrsim \text{a few}\, R_g$ into a hot, geometrically thick, advection dominated accretion flow \citep[ADAF;][]{Narayan1994, Narayan1995}, which acts as the corona. Soft X-ray seed photons from the disk are Compton upscattered in coronal plasma with optical depth to electron scattering $\tau_{\rm es} {\sim} \mathcal{O}(1)$ and promoted to the hard X-ray continuum. Within this thermal Comptonization model \citep{Shapiro1976, Sunyaev1980, Zdziarski1999}, the cutoff energy becomes a constraint on the electron temperature, with ${E_{\rm cut} \approx (2\text{--}3)\, k_{\rm B} T_{\rm e}}$. Modulation of $r_T$ sets the seed photon spectrum. Smaller $r_T$ increases the soft photon flux at higher $\dot{M}$ (and thus, higher luminosity), which softens the spectrum and cools the corona. This cooling moves $E_{\rm cut}$ toward lower energies. While well-motivated observationally, the model provides no physical mechanism for what sets $r_T$.

In this Letter, we present numerical evidence for a physical mechanism that enables disk truncation at $L/L_{\rm Edd} \approx 5 \times 10^{-3}$: evaporation of an inner accretion flow through weak Coulomb collisional coupling between ions and electrons in a ``two-temperature'' corona. Using an extreme-resolution two-temperature general relativistic radiation magnetohydrodynamics (GRRMHD) simulation evolved with the GPU-accelerated code \textit{H-AMR}, we simulate a hot ADAF-type flow from a luminosity $L/L_{\rm Edd} \lesssim 10^{-5}$ through to $L/L_{\rm Edd} \approx 0.01$. This enormous luminosity range is possible through a time-dependent rescaling of the simulation's Coulomb cross sections and opacities, just as was done in \citeauthor{Liska2024} (\citeyear{Liska2024}; hereafter, \citetalias{Liska2024}). The simulation presented here activates up to 4 levels of adaptive mesh refinement (AMR) to achieve effective resolutions of $(N_r \times N_{\theta} \times N_{\varphi}) = (13056 \times 4608 \times 4096)$. 

Only at these extreme resolutions are we able to capture the turbulence that drives accretion in the razor thin disk and the Comptonizing corona, thus realizing the phenomenological model of \cite{Esin1997}. Notably, the truncation mechanism presented here differs from the magnetic truncation mechanism in \cite{Liska2022_truncated} and G. Musoke et al. (2026, in prep.); however, this flow is also at a significantly lower luminosity compared to the disks studied in those works.

\section{Methods} \label{sec:methods}

This work is based on \citetalias{Liska2024}, who used global simulations with a uniform grid of size $(N_r \times N_{\theta} \times N_{\varphi}) = (420 \times 192 \times 192)$ to evolve a geometrically thick, two-temperature, ADAF-like flow from a mass-accretion rate of $\dot{M}/\dot{M}_{\rm Edd} = 10^{-10}$ up to $\dot{M}/\dot{M}_{\rm Edd} \approx 10^{-2}$. Throughout this work, we use the \citetalias{Novikov1973} efficiency for a spin $a = 0.9375$ black hole, $\eta_{NT} = 0.179$, to define the Eddington mass-accretion rate $\dot{M}/\dot{M}_{\rm Edd} \equiv L_{\rm Edd} / \eta_{\rm NT} c^2$, where $L_{\rm Edd} = 1.26 \times 10^{38} \left( M_{\rm BH}/M_{\odot} \right)$ erg/s. 

As the authors note, \citetalias{Liska2024}'s simulations become under-resolved as soon as the flow begins to thermally collapse upon reaching $\dot{M}/\dot{M}_{\rm Edd} \gtrsim 10^{-3}$. The purpose of this work is to follow the thermal collapse first observed by \citetalias{Liska2024} until a thermally stable disk is formed. 

We use the GPU-accelerated code \textit{H-AMR} \citep{Liska2022, Liska2026} to solve the equations of ideal two-temperature GRRMHD subject to the M1 closure approximation for the radiation pressure tensor \citep{Sadowski2013, Sadowski2017}. The simulation uses horizon-penetrating modified spherical Kerr-Schild (KS) coordinates $(x^0, x^1, x^2, x^3)$, which are related to standard spherical coordinates via $x^0 = t$, $x^1 = \log(r)$, $x^2 = \theta$, $x^3 = \varphi$ \citep{Gammie2003}, to describe the spacetime around a spinning \cite{Kerr1963} black hole. We adopt the commonly used high spin value of $a = 0.9375$, which is roughly the equilibrium spin value expected for thin, non-magnetically arrested disks \citep{Gammie2004}. 

The simulation presented here (referred to as \texttt{HiRes}) is identical to the ``lower-resolution'' (\texttt{LowRes}) Standard and Normal Evolution (SANE) run in \citetalias{Liska2024} except for five modifications. 

\begin{figure*}[!htb]
\hbox{
\psfig{figure=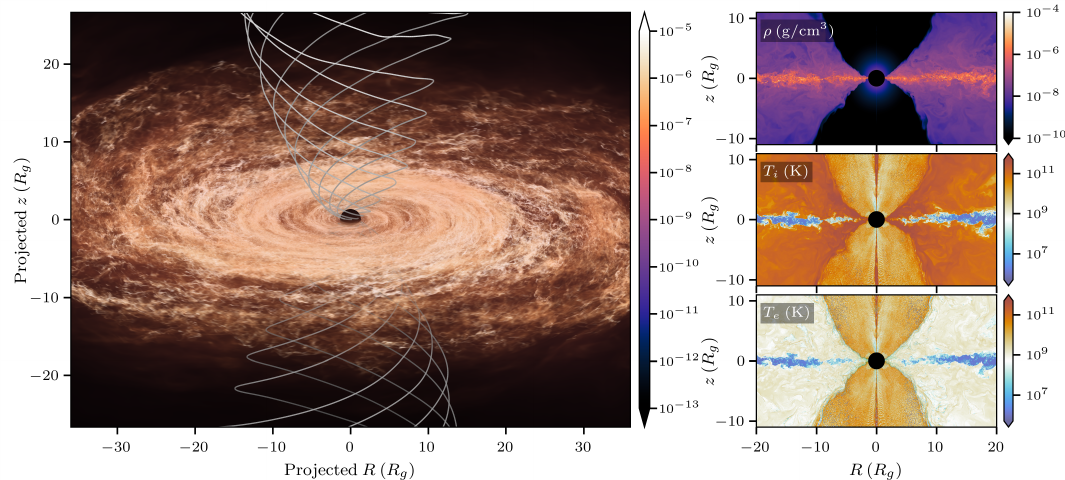, width=1.0\textwidth}
}
\caption{Left: Volume rendering of the density (in units of g/cm$^3$) of the thin disk formed in our extreme resolution simulation at $\dot{M}/\dot{M}_{\rm Edd} \approx 5 \times 10^{-3}$. Magnetic-field lines (shown in white) trace the structure of the relativistic jet launched from the black hole's horizon. Right: Density ($\rho$), ion temperature ($T_i$), and electron temperature ($T_e$) for a single poloidal slice through the simulation. A low-density inner region within 10$R_g$ of the hole is clearly visible beneath the jet. The hot, two-temperature ($T_i \gtrsim 10^{11}$~K; $T_e \gtrsim 10^9$~K) corona both sandwiches, and in some locations, penetrates into the forming thin disk. This cold ($T_i \sim T_e \sim 10^7$ K), dense ($\rho \gtrsim 10^{-6}$ g/cm$^3$) disk material extends all the way down to the ISCO of the black hole. 
}
\label{fig:volume_rendering}
\end{figure*}

(1) Both simulations are initialized with a \cite{Fishbone1976} torus, but \texttt{HiRes} uses an inner edge for the torus of $r_{\rm in}/R_g = 12.5$ and a radius for the pressure maximum of $r_{\rm max}/R_g = 25$. \texttt{LowRes} used $r_{\rm in}/R_g = 6$ and $r_{\rm max}/R_g = 12$. The torus in \texttt{HiRes} is much larger compared to \texttt{LowRes}. Smaller tori deplete of gas more rapidly and introduce a secular decrease in dimensionless $\dot{M}$, which artificially drives up the dimensionless flux on the horizon $\phi_{\rm BH}$ and pushes the flow toward the MAD state. 

(2) The \texttt{HiRes} simulation is initialized with a vector potential $A_{\varphi} \propto q^2 (r/R_g)^3$ while the \texttt{LowRes} run used $A_{\varphi} \propto q$, where $q = \rho/\rho_0 - 0.2$, $\rho$ is the rest-mass density, and $\rho_0$ is the variable density scale. The \texttt{HiRes} simulation thus has significantly more net-poloidal flux compared to \texttt{LowRes}.

(3) Both simulations change the density scale $\rho_0$ as a function of simulation time $t$, thus modifying the Coulomb cross sections and opacities as a function of $\dot{M}/\dot{M}_{\rm Edd}$. While the start time of the rescaling ($10^4 R_g/c$) and the $\dot{M}/\dot{M}_{\rm Edd}$ doubling time ($10^4 R_g/c$) is unchanged between \texttt{LowRes} and \texttt{HiRes}, we start the rescaling process in \texttt{HiRes} from $\dot{M}/\dot{M}_{\rm Edd} {=} 10^{-8}$, whereas \texttt{LowRes} started rescaling at $\dot{M}/\dot{M}_{\rm Edd} {=} 10^{-10}$. 

(4) \texttt{LowRes} used photon-number conserving Comptonization \citep{Sadowski2015} and a variable adiabatic index \citep{Sadowski2017}. Because this method is computationally costly, we adopt the simpler treatment of Compton cooling implemented in \cite{Liska2022_truncated} and set the gas adiabatic index to $\gamma_{\rm adi}=5/3$. 

(5) Four levels of AMR are used in \texttt{HiRes}. We refine locally to maintain ${\approx}19$ zones per pressure scale height, where the pressure scale height is defined as $H_P \equiv c_s / \Omega$. The effective sound speed $c_s$ includes thermal, radiation, and magnetic contributions (see Appendix~\ref{sec:simulation_evolution}). This AMR criterion results in an extreme resolution grid, $(N_r \times N_{\theta} \times N_{\varphi}) = (13056 \times 4608 \times 4096)$, which can adequately resolve the thin disk that forms in our simulation. Appendix~\ref{sec:refinement} demonstrates the layout of the AMR grid that arises self-consistently in the simulation. Similar to \texttt{LowRes}, we use 5 levels of local adaptive timestepping (LAT; see \cite{Liska2022}).

\begin{figure*}[!htb]
\hbox{
\psfig{figure=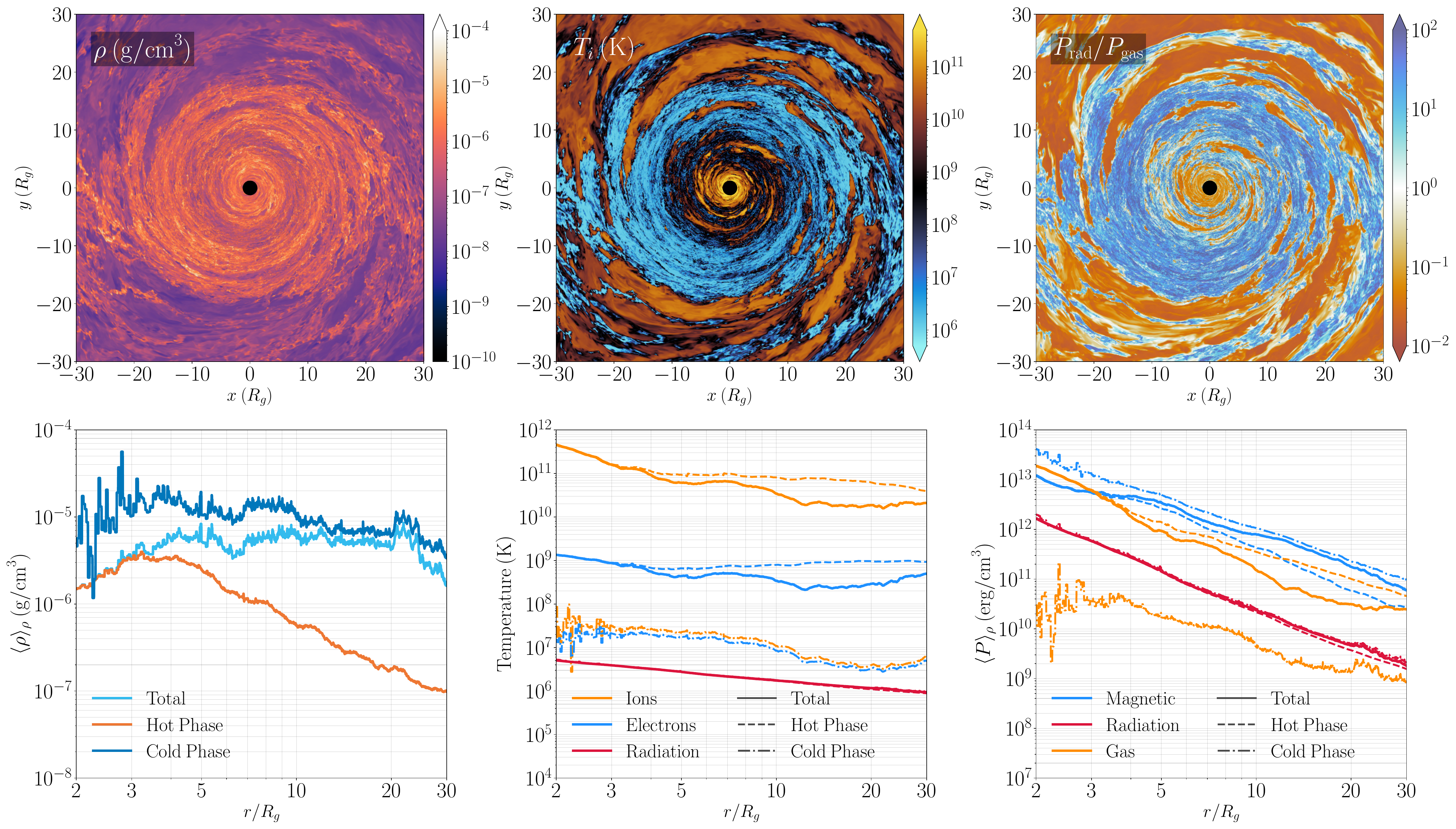, width=1.0\textwidth}
}
\caption{Top row, from left to right: Midplane cuts of density ($\rho$), ion temperature ($T_i$), and radiation-to-gas pressure ratio ($P_{\rm rad}/P_{\rm gas}$), respectively. Bottom row, from left to right: Density-weighted profiles of density, temperature, and pressure, respectively. At $r\approx 10R_g$, the hot phase ($T_i > 10^8$ K) plasma becomes magnetically supported (see pressure $\langle P \rangle_{\rho}$ panel, blue and orange dashed lines), prompting a transition to an inner multiphase coronal flow. Cold phase ($T_i < 10^8$ K) material is magnetically dominated at all radii, and radiation dominates gas pressure within the cold phase. 
}
\label{fig:midplane_temperature_pressure}
\end{figure*}

We evolve the simulation until $t = 19.8 \times 10^4 R_g/c$ and focus on the final $5 \times 10^3 R_g/c$, when AMR activates around $\dot{M}/\dot{M}_{\rm Edd} \approx 10^{-3}$ (see Appendix~\ref{sec:time_evolution}). The inflow timescale measured at 30$R_g$ is about comparable to this window, so the simulation is likely not in a true inflow equilibrium. Further, as was noted in \citetalias{Liska2024}, the sudden loss of thermal energy that precedes formation of the disk revokes the radial thermal pressure support present in the ADAF, resulting in a phase of angular-momentum-conserving inflow for the disk. The analysis performed here is after this initial phase when the disk is fully turbulent and accreting self-consistently.

\section{Forming a Thin Disk} \label{sec:disk_formation}

Figure~\ref{fig:volume_rendering} demonstrates the main result of this paper: the formation of a razor thin disk with a luminosity $L/L_{\rm Edd} \approx 5 \times 10^{-3}$. Through raycasting without accounting for the spacetime curvature induced by the spinning black hole, we can peer through the surrounding hot ADAF-like atmosphere to see the razor thin disk that condensed out of the hot inflow. At this instant in time, the mass-accretion rate is $\dot{M}/\dot{M}_{\rm Edd} \approx 5 \times 10^{-3}$, within the range where the presence of thin disks in the hard state is debated. While the outer regions of the simulation domain are still relaxing, the plasma in the inner 20$R_g$ has radiatively collapsed. The rendering displays a low-density inner region within $10 R_g$, fed by the cold disk material at larger radii. Poloidal cuts through the simulation domain in Figure~\ref{fig:volume_rendering} show that the plasma ``sandwiching'' this disk, and in some cases, penetrating into the disk, is both incredibly hot, with electron temperatures exceeding $T_e \gtrsim 10^9$ K, and two-temperature, with typical ion-to-electron temperature ratios $T_i/T_e \gtrsim 10^2$. The presence of a relativistic jet launched by the simulation is in accord with hard state observations that often find compact radio jets. 

\setcounter{footnote}{0}

Figure~\ref{fig:midplane_temperature_pressure} provides a quantitative view into the multiphase nature of this flow. By dividing the flow into hot and cold phases using a simple cut on ion temperature\footnote{This temperature roughly corresponds to the thermally unstable transition to a two-temperature flow in our simulations \citep{Shapiro1976} since $\gtrsim99$\% of the volume in the inner $20 R_g$ has $T_i>T_e$ above $T_i = 10^8$ K.} (hot phase: $T_i > 10^8$ K; cold phase: $T_i < 10^8$ K), we see that the cold phase is more dense, magnetically supported, and radiation dominated when compared to the hot phase. The density of the cold phase is enhanced relative to the hot phase by a factor $\gtrsim 3$ beyond $3 R_g$. Cold phase material is detected near the innermost stable circular orbit (ISCO; 2.04 $R_g$), reaching densities in excess of $\langle \rho \rangle_{\rho} \gtrsim 10^{-5}$ g/cm$^3$; however, cold material comprises ${\sim} 0.1$\% of the mass at the ISCO and likely would not produce an appreciable signal. Here, the angle brackets $\langle ... \rangle_{\rho}$ denote a density-weighted average by phase, with $\sigma \equiv b^2/4\pi \rho c^2 > 3$, i.e., jet, material omitted. 

While there is cold disk material present within $10 R_g$, counter to standard truncated disk models, the midplane cut of $T_i$ in Figure~\ref{fig:midplane_temperature_pressure} shows a gradual transition around $(8\text{--}12)\, R_{\rm g}$ from a fully formed, cold disk to a multiphase, hot inner flow. Pressure profiles divided by phase (bottom right panel of Figure~\ref{fig:midplane_temperature_pressure}) indicate that the flow becomes magnetic-pressure supported within a transition radius of $r_T \approx 10 R_g$, while beyond $r_T$, the hot phase is gas-pressure dominated. 

\begin{figure}[!htb]
\centering
\includegraphics[width=\columnwidth]{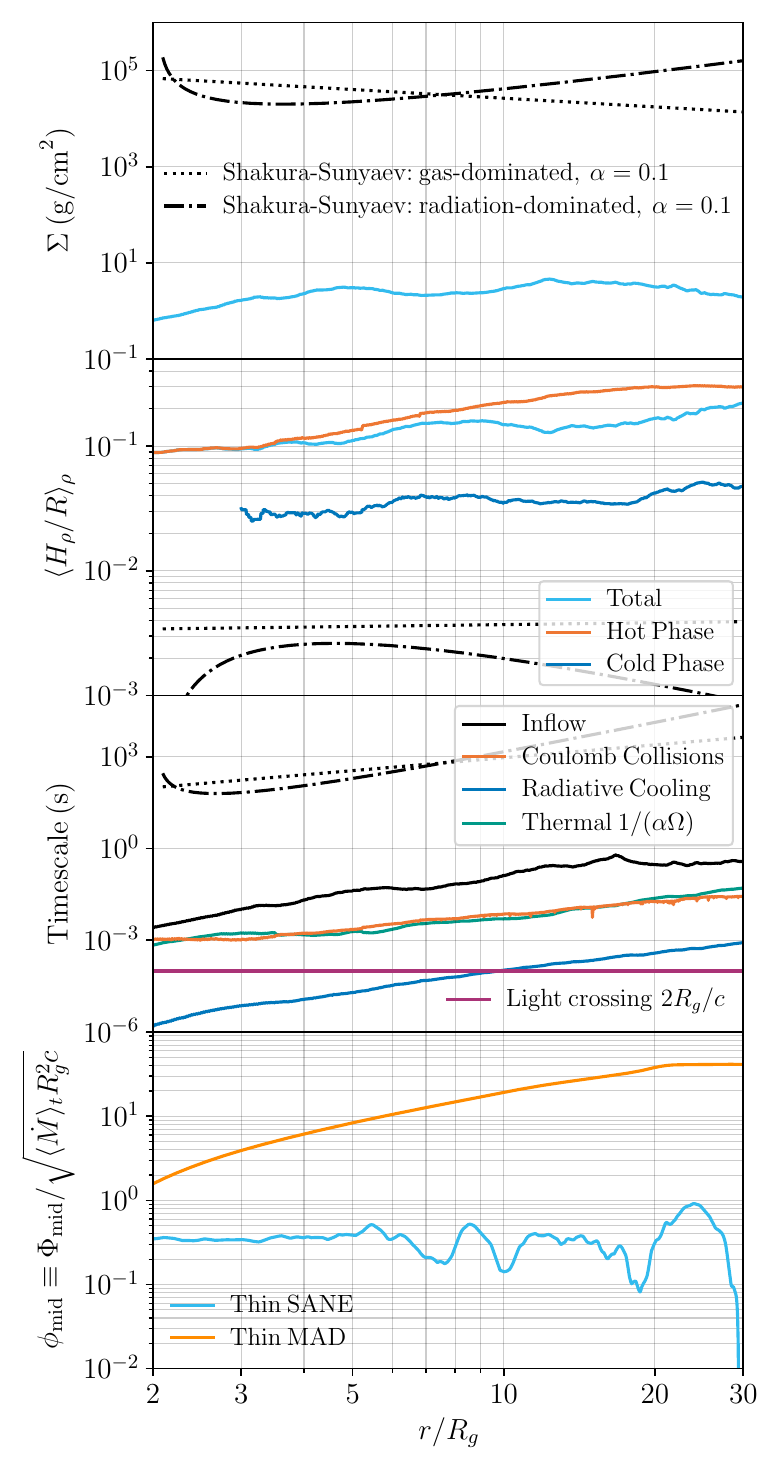}
\caption{From top to bottom: Radial profiles of surface density ($\Sigma$), disk thickness ($H_{\rho}/R$), accretion timescales, and dimensionless poloidal magnetic flux through the midplane ($\phi_{\rm mid}$). The theory curves for the \citetalias{Shakura1973} gas-dominated (dotted) and radiation-dominated (dot-dashed) solutions are over plotted where relevant. Hot-phase ($T_i > 10^8$ K) plasma becomes magnetically supported at a transition radius coincident with $t_{\rm eq} \approx t_{\rm thm}$, when Coulomb collisional cooling and turbulent heating are in rough thermal balance. The inner $10 R_g$ of the simulation is radiatively compact, with electrons cooling on timescales shorter than the light-crossing time, as would be expected of a corona (note, 1 s $\approx 2 \times 10^4 R_g/c$).}
\label{fig:timescales}
\end{figure}

Figure~\ref{fig:timescales} shows radial profiles of the surface density $\Sigma$, density scale height $H_{\rho}$ by phase, thermodynamic timescales, and magnetic flux through the midplane (see Appendix~\ref{sec:definitions} for these definitions). Unlike the standard gas-dominated \citetalias{Shakura1973} disk, which at $10^{-3} \lesssim \dot{M}/\dot{M}_{\rm Edd} \lesssim 10^{-2}$ should apply, the surface density does not increase inward. Rather, $\Sigma (r)$ is relatively flat, with a gradual drop within 5$R_g$ approaching the black hole/ISCO. The vertical thickness, i.e. $H_\rho/R$, of both the cold and the hot phase is relatively flat with radius, similar to the \citetalias{Shakura1973} gas-dominated branch. Notably, the disk thickness is significantly smaller for the cold phase, reaching down to $H_{\rho}/R \approx 3 \times 10^{-2}$ in the radial range $3 < r/R_g < 5$. We do not plot $H_{\rho}/R$ for the cold phase within $3 R_g$ as $\lesssim 1$\% of the mass at those radii is in cold gas. With our effective resolution of 4608 zones in $\theta$, we resolve the cold phase density scale height $H_{\rho} (T_i < 10^8 \: \rm{K})$ with ${\approx} 44$ zones, which is comparable to the resolutions used in shearing-box simulations of coronae \citep{Jiang2014}. Appendix~\ref{sec:refinement} shows quality factors for capturing the growth of the magnetorotational instability \citep[MRI;][]{Balbus1991} in our simulation. The quality factors are all above the threshold requirements of \cite{Hawley2011}.

Thermodynamic timescales are calculated based on the region bounded by the surfaces with zero Bernoulli parameter, i.e., the bound plasma. We find no evidence for a coronal wind in this simulation, and the corona is in a state of net inflow. Beyond $\approx 10 R_g$, the Coulomb energy equilibration timescale $t_{\rm eq}$ is below the thermal timescale $t_{\rm thm}$, which is calculated based on the total Maxwell stress (see Appendix~\ref{sec:definitions}). This plasma is expected to form a one-temperature disk, with a hot corona sandwiching the disk from above and below. The $T_i$ and $T_e$ panels in Figure~\ref{fig:volume_rendering} support this hypothesis. 

The two timescales become equal, i.e., $t_{\rm eq} \approx t_{\rm thm}$, within $r/R_g = 10$. In a steady state, this equivalence implies a rough balance between heating and cooling for the \textit{ions}, with the equilibration time $t_{\rm eq}$ setting the ion cooling timescale in the two-temperature corona \citep{Bambic2024}. Note that the balance is approximate; Coulomb collisions also radiate the compressive work done by gravity on the inflow, which is most significant at smaller radii. The electron cooling timescale $t_{\rm IC}$, which includes both inverse Compton and synchrotron losses (see Appendix~\ref{sec:definitions}) is more than two orders of magnitude shorter, implying that the condition for a two-temperature corona is $t_{\rm eq} \gg t_{\rm IC}$, not $t_{\rm eq} \gtrsim t_{\rm inf}$, where $t_{\rm inf}$ is the inflow timescale. Indeed, $t_{\rm inf} > t_{\rm eq}$ at all radii, consistent with the expectation that a thin disk emits locally dissipated energy without further advection.

Electron cooling becomes shorter than the light-crossing time of the black hole, $t_{\rm cross} = 2 G M_{\rm BH}/c^2$, at $r/R_g \approx 10$. Observationally, coronae are defined as radiatively compact structures, where the radiative compactness $\ell$ can be defined $\ell = t_{\rm cross}/t_{\rm IC}$ \citep{Fabian2015}. Thus, in the absence of detailed spectral modeling, the hot, multiphase inner flow in our simulation possess the observational qualities of a corona. 

The bottom panel of Figure~\ref{fig:timescales} shows the dimensionless poloidal magnetic flux distribution in the midplane of the thin disk simulation, $\phi_{\rm mid}$ \citep{Begelman2022}. We normalize the midplane magnetic flux in analogy with the dimensionless parameter $\phi_{\rm BH}$ used to quantify whether or not a flow is in the magnetically arrested disk (MAD) state \citep{Tchekhovskoy2011, McKinney2012}. A comparison curve to a thin MAD from Bambic et al. (2026, in prep.) is overplotted in orange. At all radii, $\phi_{\rm mid}$ in the thin SANE flow presented in this Letter is nearly an order of magnitude lower than would be expected in thin MADs (see, e.g., \cite{Scepi2024}). The coherent, everywhere positive flux distribution that defines the thin MAD out to $20 R_g$ is clearly absent from our thin-disk flow. Flux eruptions, a hallmark of the MAD state, are absent in this flow, and disruptions to the disk's integrity are thermodynamic in origin. 

Despite being ``SANE'', the flow launches a powerful jet, with Poynting flux luminosity $\dot{E}_{\rm jet} = 7.1 \times 10^{-3} L_{\rm Edd}$. The dimensionless flux on the black hole is $\phi_{\rm BH} \approx 25$, implying that the jet power is diminished by more than 75\% compared to a thick-disk MAD at matched $\dot{M}$. Our measured $\phi_{\rm BH}$ is short of $\phi_{\rm BH} \approx 32$, the saturation limit expected from simulations of thin disks \citep{Liska2022_truncated, Curd2023}. During the low-$\dot{M}$ phase of the simulation, however, when the disk is geometrically thick ($H_{\rho}/R \sim 0.3\text{--}0.4$), the black hole is \textit{over}-saturated with magnetic flux (Figure~\ref{fig:time_evolution} in Appendix~\ref{sec:time_evolution}), reaching $\phi_{\rm BH}$ values in excess of 75. After $t = 1.5 \times 10^5 R_g/c$, when the normalized flux reaches a peak of $\phi_{\rm BH} \approx 10^2$, the dimensionless mass-accretion rate $\dot{M}/\rho_0 R_g^2 c$ rises by more than an order of magnitude while the horizon-penetrating magnetic flux remains relatively constant, suppressing $\phi_{\rm BH}$. 

This rise in dimensionless $\dot{M}$, which is independent of the rescaled $\dot{M}/\dot{M}_{\rm Edd}$, is an ``outside-in'' cooling effect. At $r = 40 Rg$, the equilibration time becomes shorter than the inflow time, $t_{\rm eq} \lesssim t_{\rm inf}$, at $\dot{M}/\dot{M}_{\rm Edd} \approx 2 \times 10^{-4}$. A similar transition occurs at $30 R_g$ when $\dot{M}/\dot{M}_{\rm Edd} \approx 4 \times 10^{-4}$, and at $20 R_g$ when $\dot{M}/\dot{M}_{\rm Edd} \approx 6 \times 10^{-4}$. Ions are no longer advective once $t_{\rm eq} \lesssim t_{\rm inf}$, which enables them to radiate their thermal energy locally. The thermal pressure gradient assisting the flow against gravity is slowly drained at progressively smaller radii, triggering a \textit{radial} thermal collapse that drives up the dimensionless $\dot{M}$. Our rescaling procedure adjusts to maintain the slow rise in $\dot{M}/\dot{M}_{\rm Edd}$ such that the final \textit{vertical} thermal collapse to a thin disk occurs when $t_{\rm eq} \lesssim t_{\rm thm}$. 

\section{Corona-dominated Emission} \label{sec:coronal_emission}

\begin{figure}[!htb]
\centering
\includegraphics[width=\columnwidth]{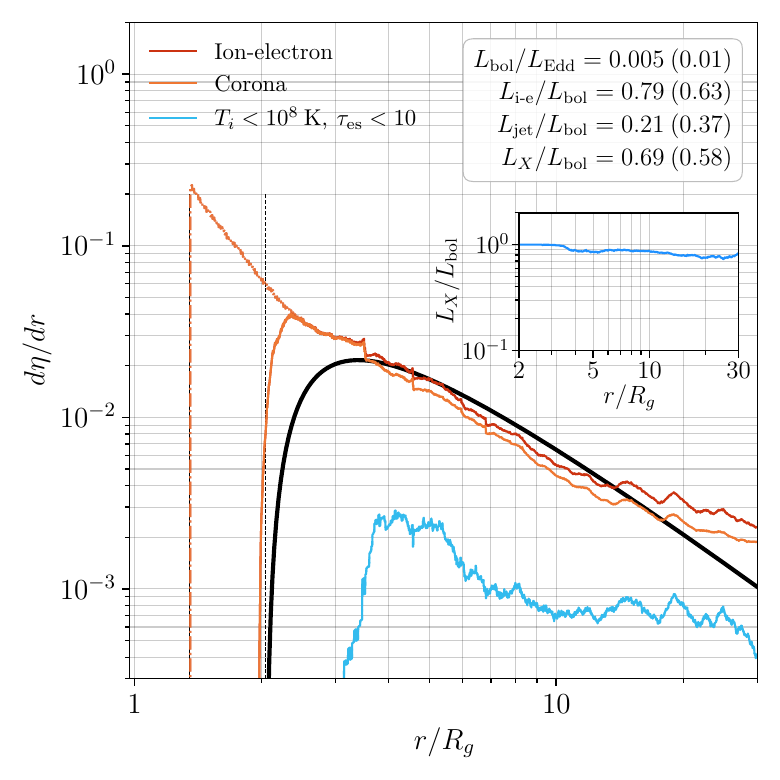}
\caption{Total volumetric emission rate (red) of ion-electron plasma (see text), split by ``corona'' (orange) and ``disk'' (blue) as a function of radius, compared to the \citetalias{Novikov1973} theoretical prediction (black). Solid lines show radiation expected to escape based on tracing radiation energy flux streamlines (see Appendix~\ref{sec:capture_fraction}) while dashed lines show the total emission rate. The summary panel refers to the bolometric luminosity $L_{\rm bol}$ out to $30 R_g$. We find the coronal heating fraction $L_X/L_{\rm bol} \gtrsim 80$\% at all radii within $r = 30 R_g$ (see inset), consistent with the expectation that the coronal luminosity $L_X$ should be the dominant contributor to the X-ray spectrum in the hard state.}
\label{fig:coronal_heating_efficiency}
\end{figure}

Figure~\ref{fig:coronal_heating_efficiency} shows the volumetric emission rate based on the radiative source term $G_t$ (see Appendix~\ref{sec:emission_diagnostics}) as a function of radius. The black curve shows the \citetalias{Novikov1973} prediction (with corrections from \cite{Page1974}). We present the emission rate such that $\eta \equiv \int (d\eta/dr) dr \equiv L_{\rm bol}/\langle \dot{M} c^2 \rangle_t$ for an averaging window of 175 $R_g/c$, i.e., the range where we had tracers for the floored material and the volumetric emission rate output by the code. Similar curves can be found in \cite{Dhang2025} and \cite{Hankla2025}, whose work inspired this analysis. 

We define the corona based on the ion temperature, optical depth to electron scattering $\tau_{\rm es} \equiv \int \chi_{\rm ion} \kappa_{\rm es} \rho \sqrt{-g} d \theta$, where the integral is from each pole to the midplane, and the ion fraction $\chi_{\rm ion}$, based on the tracer fluids injected in the disk and with floored (jet) plasma (see Appendix~\ref{sec:emission_diagnostics}). We refer to plasma with $\chi_{\rm ion} > 0.5$ as ``ion-electron'' plasma, as we expect that floored plasma would be pair rich and artificially enhanced by the density floors. Coronal plasma is assumed to be ion-dominated ($\chi_{\rm ion} > 0.5$), and the coronal emission is weighted by $\chi_{\rm ion}$. Any plasma with ion temperature $T_i \gtrsim 10^9$ K, independent of optical depth, is assumed to be ``corona.'' Plasma with $10^8 \: {\rm{K}} < T_i < 10^9 \: {\rm{K}}$ is only counted as ``corona'' if $\tau_{\rm es} \leq 1$. Our disk emission does not emerge from plasmas with large optical depths, and indeed, our ``disk'' has $\tau_{\rm es} \lesssim 10$.

\begin{figure*}[!htb]
\hbox{
\psfig{figure=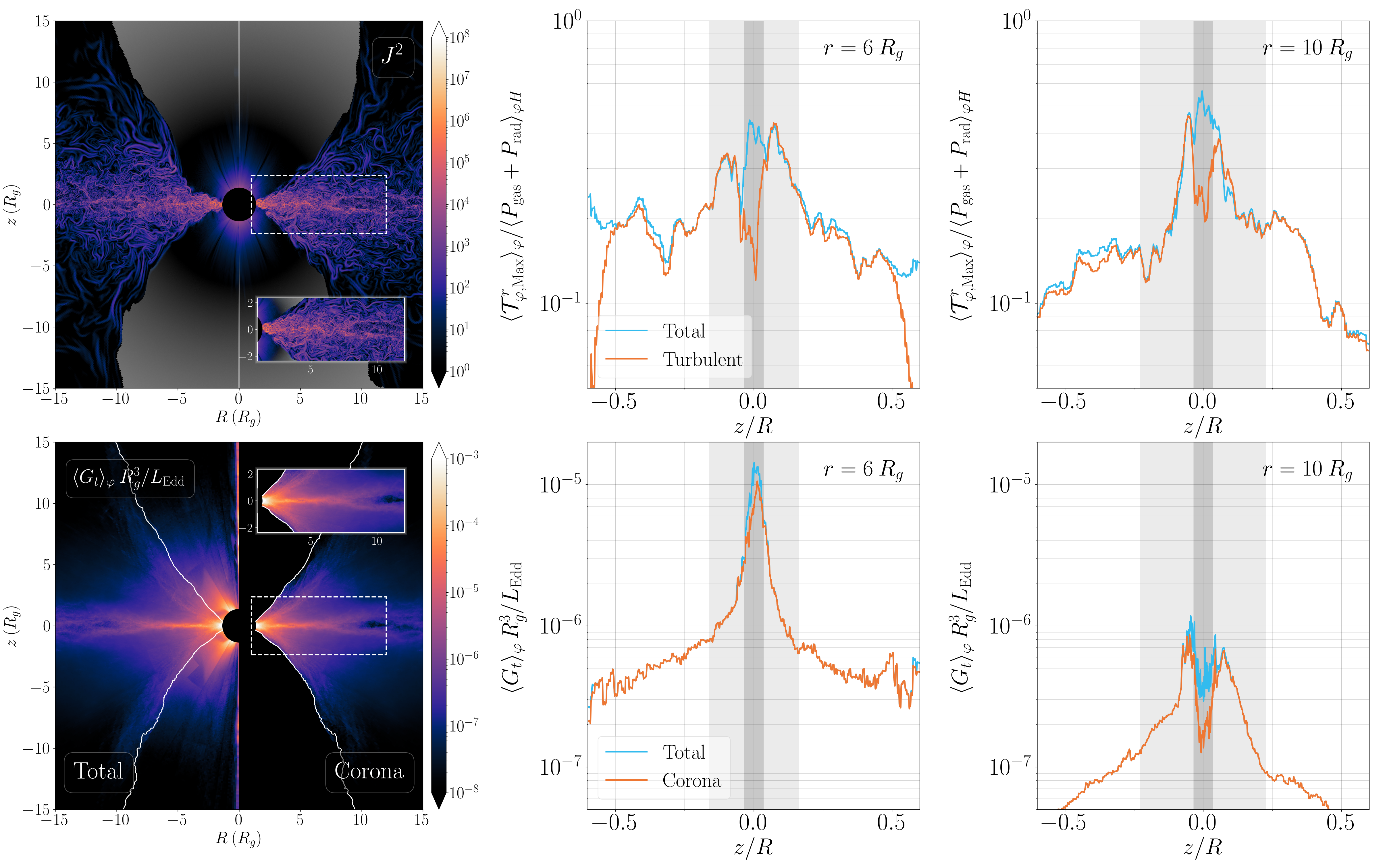, width=1.0\textwidth}
}
\caption{Top left: Poloidal cut of spatial current density $J^i$ squared. Bottom left: Volumetric emission rate based on the radiation source term $G_t$, azimuthally averaged and normalized by $L_{\rm Edd}/R_g^3$. The left half of the panel shows the total emission, while the right half shows that emerging from coronal plasma alone. Emission from within the white contour is 99\% attributable to the jet. Top middle and top right: Vertical profiles of the total (cyan) and turbulent (orange) Maxwell stress, normalized by the midplane-averaged combined gas ($P_{\rm gas}$) and radiation ($P_{\rm rad}$) pressures at $r = 6 R_g$ (middle) and $10 R_g$ (right). The gray regions denote $\pm H_{\rho}$ for the hot phase (light gray) and cold phase (darker gray). Bottom middle and bottom right: Vertical profiles of volumetric emission rate for the total (cyan) and corona (orange) at $r = 6 R_g$ (middle) and $10 R_g$ (right). 
}
\label{fig:Stresses_J2_Qrad}
\end{figure*}

Coronal emission is the dominant source of energy loss from ion-electron plasma, with the coronal luminosity (denoted $L_{X}$) exceeding 75\% of the bolometric luminosity $L_{\rm bol}$ at all radii (see inset panel of Figure~\ref{fig:coronal_heating_efficiency}). The total emission is in remarkable agreement with the \citetalias{Novikov1973} prediction at all radii beyond ${\approx} 3 R_g$. Within $r=3 R_g$, there is a dramatic increase in emission, which is entirely due to the corona, as the flow plunges from the ISCO at $r=2.04 R_g$ toward the horizon ($r \approx 1.35 R_g$). By tracing streamlines of radiation energy flux (see Appendix~\ref{sec:capture_fraction}), our M1 scheme would conclude that this emission is largely captured by the black hole; however, raytracing studies may well conclude that this region is a source of significant coronal emission. With our simple capture prescription, we can divide the coronal luminosity $L_X$ by the luminosity emitted by ion-electron plasma $L_{i\text{-}e}$ to find a coronal heating fraction of $L_X/L_{i\text{-}e} \approx 87$\%. 

The jet emission, which is entirely due to injection of floored plasma, comprises about 40\% of the total emission. Much of this emission gets swallowed by the black hole in our M1 scheme, so only ${\approx} 20$\% of the escaping radiation appears to originate with the jet. By setting the energy floor based on the gas + radiation energy density, our jets emit substantially less than those in previous M1 radiation GRMHD simulations (e.g., \cite{Morales2018}; \cite{Chael2019}). 

Disk emission is enhanced beyond ${\approx}12 R_g$, where the disk is most fully formed. Similar trends are seen in both the collapsing GRRMHD disk of \cite{Dexter2021} and the time-steady $\dot{M}/\dot{M}_{\rm Edd} \approx 10^{-2}$ cooling-function regulated model of \cite{Hankla2025}; the origin of the enhancement may not purely be a relaxation effect. Regardless, emission beyond $12 R_g$ contributes only 25\% of the total escaping luminosity at $30 R_g$ in the simulation. If the disk were perfectly described by \citetalias{Novikov1973} beyond $12 R_g$, the simulation would attribute $0.5$\%~$L_{\rm bol}$ less to the total escaping luminosity.

\section{A Turbulent Corona} \label{sec:turbulent_corona}

While the black hole's horizon is threaded by ordered magnetic flux, the corona and disk have a far more disordered and turbulent magnetic fields. Figure~\ref{fig:Stresses_J2_Qrad} provides a view into the angular momentum transport and heating mechanisms that power the coronae in our simulation. In the top center and right panels, we show the total (cyan) and turbulent (orange) Maxwell stress (see Appendix~\ref{sec:definitions} for definition). The stresses are normalized to the sum of the gas thermal and radiation pressure, averaged over a density scale height $H_{\rho}$ centered on the midplane. Stress profiles are shown at two radii, 6 and 10$R_g$. At both radii, the mean Maxwell stress dominates within one cold-phase density scale height of the midplane, while the turbulent stress dominates in the surface layers. Turbulent stress peaks just above the cold phase $H_{\rho}$, within one hot-phase $H_{\rho}$ of the midplane.

The top left panel of Figure~\ref{fig:Stresses_J2_Qrad} shows the spatial component of the current density $J^i$, squared, the intensity of which should correlate with dissipation in the flow (although, without a resolved resistivity, this correlation is not direct). Turbulent structures with regions of intense current are present throughout the inner coronal flow at all heights, with particularly intense structures visible close to the horizon. There is no indication of a large-scale coherent midplane current sheet, as would be expected in MAD flows \citep{Ripperda2022}. Because the flux distribution through the midplane is approximately flat with radius, as indicated by the radial profiles of $\phi_{\rm mid}$ in Figure~\ref{fig:timescales}, the disk is well-described as having zero net-vertical magnetic flux. We find no evidence for a sign-definite $z-\varphi$ mean Maxwell stress, as expected from the lack of a significant coronal wind. Coherent \textit{toroidal} field is present in the thin disk, which may have been generated through shear on a mean radial magnetic field (\S\ref{sec:magnetic_support}).

The rightmost panel of Figure~\ref{fig:Stresses_J2_Qrad} shows the poloidal distribution of the emission rate, split by total (left side) and corona (right side). Vertical profiles of the same emission rate are shown in the right half of the center panel. There is a clear dearth of emission in the thin-disk region around $r=10R_g$, where the mean Maxwell stress dominates angular momentum transport (see left center panels in Figure~\ref{fig:Stresses_J2_Qrad}). Since mean stresses also dominate at $r = 6 R_g$, the lack of midplane emission at $r=10 R_g$ appears to be a property of the cold phase emitting less than the hot phase, rather than evidence of weakened turbulence at the midplane. 

Emission inside of 10$R_g$ is primarily concentrated within the midplane, both for the total and for the corona. The vertical profile of the emission rate at $r = 6 R_g$ (top of center right panels in Figure~\ref{fig:Stresses_J2_Qrad}) provides evidence for coronal emission dominating the total emission at all heights, including at the midplane. Coronal plasma penetrating down into the midplane is the primary source of emission within $10 R_g$, in spite of the presence of cold disk material. In this way, our multiphase corona is not well-described by the \cite{Haardt1991} ``sandwich'' model, which assumes a clear boundary between the midplane disk and coronal surface layers.

\section{Discussion}

The accretion disk presented in this Letter shares a number of promising features with observed hard state XRBs. First, there is \textit{some} disk emission at a luminosity of $L/L_{\rm Edd} \approx $ 0.5\%, as is expected from observations \citep{Miller2006, Tomsick2008, Reis2010}. Second, despite the presence of a disk, the majority of the radiation is released in the corona, with ${\approx} 87$\% of the escaping, non-floored emission originating within plasma that we classify as ``corona.'' This high ``coronal heating fraction'' is consistent with hard state observations \citep{Dunn2010}.

Third, our flows launch a persistent jet, with a kinetic luminosity of $\dot{E}_{\rm jet} = 7.1 \times 10^{-3} L_{\rm Edd}$ (efficiency $\eta_{\rm jet} \equiv \dot{E}_{\rm jet}/\dot{M} c^2 \approx 25\%$). Hard state XRBs display the signs of compact radio jets \citep{Dhawan2000, Stirling2001}, although resolving their angular extent is challenging. Fourth, the presence of cold disk material extending to within a few $R_g$ of the black hole may hint at both the origin of the ``reflector'' used for X-ray modeling of disks and a means for producing the relativistically broadened Fe-K$\alpha$ lines frequently detected in hard-state spectra \citep{Garcia2015, Furst2015, WangJi2018, Kara2019}. Each of these features comes with caveats.

\subsection{Optical Depth of the Disk}

While ${\approx}13$\% of the ion-electron plasma's emission comes from cold ($T_i < 10^8$) and optically thick ($\tau_{\rm es}~{>}~1$) plasma, we find no $\tau_{\rm es} > 10$ material. Our flows are still at relatively low mass-accretion rates and thus, surface densities. Because both the hot and cold phases in the inner regions of the flow are magnetically supported, we expect that $\Sigma \propto \dot{M}/\dot{M}_{\rm Edd}$ to first order (although, additional powers of $\dot{M}/\dot{M}_{\rm Edd}$ may enter through the scale height). Based on $\Sigma$ in Figure~\ref{fig:timescales}, a factor of 2 increase to $\dot{M}/\dot{M}_{\rm Edd} \approx 0.01$ drives $\tau_{\rm es} \equiv \kappa_{\rm es} \Sigma / 2$ above 1 only from $(10\text{--}22) R_g$ and in a narrow peak around ${\approx} 5 R_g$. Truly optically thick $\tau_{\rm es} \gtrsim 1$ material has a covering fraction of $\approx 40$\% in the ``disk'' region from $r \approx (10\text{--}20) R_g$ at this mass-accretion rate of $\dot{M}/\dot{M}_{\rm Edd} \approx 5 \times 10^{-3}$.

The fate of the flow remains an open question as $\dot{M}/\dot{M}_{\rm Edd}$ rises. Higher accretion rates may prompt the formation of more cold, optically thick disk material out of the flow; however, the seed photons provided by this enhanced disk emission may trigger runaway cooling of the corona. Accurate treatments of Comptonization, beyond the simple prescription used in this work, would be necessary to adequately assess the survival of the hot corona at higher luminosities. 

Naively, we expect that our coronae are overcooling on account of the gray treatment of the radiation field. However, because the condensation of the disk out of the hot flow is a result of Coulomb collisions \citep{Liu2007}, the rate of which scales as $\rho^2$, we expect that the condensation process should depend only weakly on the radiation treatment so long as electron temperatures remain within the observationally motivated narrow range $5 \times 10^8 \: {\rm{K}} \lesssim T_e \lesssim {\rm{few}} \times 10^9 \: {\rm{K}}$. The weakness of the magnetic fields in our simulation relative to those in MAD flows implies that ${\approx} 90$\% of the radiative cooling comes from our Compton loss term (Equation (35) in \cite{Sadowski2017}); our approximate treatment of synchrotron cooling likely has a negligible effect so long as the radiation temperature is primarily set by Compton and free-free losses. 

\subsection{Spectrum of the Corona}

Coronae are observationally defined as the structure that produces X-ray continuum emission at energies $E \gtrsim 1 \: \rm{keV}$. Without evolving the full frequency-dependent radiation field, our assessment of how much energy emerges from our corona, or indeed if the hot flow fed by a thin disk in our simulation even \textit{is} a corona, is only approximate. The tenuous hot atmosphere in our simulation has $\tau_{\rm es} \lesssim 1$, so disk photons may not undergo multiple scatterings deep into the hard X-ray powerlaw before escaping the flow. In this sense, the spectrum may be too soft to model the hard state. Raytracing is required to model the spectrum.  

Recent work has argued that the physics of magnetic reconnection \citep{Beloborodov2017} and strongly magnetized turbulence \citep{Groselj2024} alone may be able to produce hard state spectra. In these models, reconnecting plasmoids \citep{Sironi2020, Sridhar2021}, or \alf waves within a turbulent corona \citep{Nattila2022}, rather than hot electrons, act as the scatterers that Compton upscatter photons to produce the hard X-ray spectrum. Generally, these works rely on pair domination for establishing the optical depth. Quantum electrodynamic (QED) processes in near vacuum may self-consistently produce sufficiently many pairs to achieve the required optical depths \citep{Nattila2024}, particularly when the corona is a pristine pair plasma. Observationally, recent results on the XRB MAXI J1820+070 find low equilibrium pair densities \citep{Zdziarski2021}, so the optical depths in this simulation may be robust, at least in the hot flow, although this remains as an important open problem.

Our coronal densities are set by ions, which provide additional inertia to waves/plasmoids. This inertia introduces the constraint that ion $\sigma$ be $\gtrsim 1$ for bulk Comptonization to dominate over thermal Comptonization in reconnecting current sheets \citep{Sridhar2023}, although more modest $0.01 \lesssim \sigma \lesssim 0.2$ may be sufficient (see \cite{Groselj2026}, which is primarily focused on AGN coronae). Figure~\ref{fig:AMR_layers} in Appendix~\ref{sec:refinement} shows the ion $\sigma$ in our simulation. Generally, we find that the bulk of our corona has $\sigma \lesssim 10^{-2}$, although particularly near the jet sheath, regions with $\sigma \gtrsim 0.1$ appear.

\subsection{Magnetic Support} \label{sec:magnetic_support}

Key features of this flow were anticipated in earlier works. \cite{Mishra2020} argued that magnetically supported disks accrete more rapidly and at lower surface densities. Our simulation shows similar behavior (top panel of Figure~\ref{fig:timescales}), in line with theoretical predictions \citep{Pariev2003, Begelman2007}, local simulations \citep{Salvesen2016_MagDom, Bambic2024}, and global simulations focused on active galactic nucleus (AGN) fueling in both the sub-Eddington \citep{Jiang2019} and super-Eddington \citep{Hopkins2024_sim, Kaaz2025} regimes. 

Since $\phi_{\rm mid}$ is approximately flat with radius (bottom panel of Figure~\ref{fig:timescales}), our flows have no significant net-poloidal flux in their disks. We find no evidence for substantial wind-driven torques, as would be required in the jet-emitting disk (JED) models of \cite{Ferreira1997} and \cite{Ferreira2006}, which have been leveraged to model spectral transitions and modulation of the transition radius $r_T$ in XRBs \citep{Marcel2018_JED, Marcel2018_Transitions}.

The mean toroidal fields in our thin disk, which produce the dominant mean Maxwell stresses at the midplane in Figure~\ref{fig:Stresses_J2_Qrad}, cannot be sourced by the weak and incoherent vertical field. Instead, coherent \textit{radial} field ($B^R$) generates the mean toroidal field ($\langle B^{\varphi} \rangle_{\varphi}$) through shear. At the order-of-magnitude level, the mean radial field $\langle B^R \rangle_{\varphi}$ is about (5-10)\% of the root-mean-squared radial field, integrated over the cold-phase $H_{\rho}$. Toroidal field can be generated via $\partial_t B^{\varphi} \propto (d\Omega/d \ln{R})\langle B^R \rangle_{\varphi}$, so long as buoyant escape of the toroidal field does not outpace this shear-driven winding. 

The cold disk has a temperature $T \approx 5 \times 10^6$ K and a thermal scale height of $H_{T} \equiv c_s/\Omega \approx 0.03 R_g$. Our simulations have only 4 zones across this thermal scale height, despite the extreme resolutions used. Whether or not the toroidal field would persist is thus an open question. Shearing-box studies from \cite{Squire2025} find that toroidal fields without net-poloidal flux initialized with midplane $\beta_{\rm gas} \equiv P_{\rm thm}/P_{\rm mag} \ll 1$ arrive at a state characterized by $\beta_{\rm gas} \sim 1$ once the thermal scale height is well-resolved. The $\beta_{\rm gas} \approx 10^{-3}$ and $\beta_{\rm tot} \equiv (P_{\rm rad} + P_{\rm gas})/P_{\rm mag} \approx 0.03$ state in our thin disk should be quite Parker unstable, so survival of this magnetically dominated state is unclear. Vector potential plots (not shown) indicate at least two large-scale loops of opposite polarity above and below the midplane, with flux sometimes closing through the corona or joining the open-field jet. This configuration is somewhat akin to the double-loop configuration used in e.g., \cite{Zhang2025}, although our fields were initialized from a single loop.

Cold phase material, with radiation-to-gas pressure ratio $P_{\rm rad}/P_{\rm gas} \gtrsim 10$ (bottom right panel of Figure~\ref{fig:midplane_temperature_pressure}), is in the regime of radiation-dominated thermal \citep{Shakura1976, Pringle1976, Piran1978} and viscous \citep{Lightman1974_instability, Lightman1974_time_dependence} instability. The magnetic pressure support afforded by the ordered (mean Maxwell stress exceeds the turbulent component, left panel of Figure~\ref{fig:Stresses_J2_Qrad}) magnetic field prevents an unmitigated thermal collapse \citep{Jiang2013}. 

The hot-phase plasma in the inner corona is subject to the thermal instability that afflicts two-temperature accretion flows \citep{Shapiro1976}. Cold disk material condensing out of this hot flow \citep{Liu2007} is a consequence of this thermal instability; however, we find no evidence of a runaway cooling and collapse of our corona. Rather, the enhanced surface density of the midplane relative to the surface layers, combined with the inhomogeneity of turbulent heating (\S\ref{sec:turbulent_corona}) prompt condensation primarily in the midplane. The hot surface layers, which are magnetically supported, are maintained at low $\Sigma$, where Coulomb collisions are weak enough to keep the flow two-temperature. This mechanism of disk evaporation into a two-temperature corona was anticipated by \cite{Huang2023} and \cite{Bambic2024_Conduction}.

\subsection{Jet Launching}

A persistent, albeit weakened, radio jet with $\phi_{\rm BH} \approx 25$ features prominently in our simulation (see volume rendering of magnetic-field lines in Figure~\ref{fig:volume_rendering}). Our normalized flux on the horizon is similar to that found in a thin MAD by \cite{Avara2016}; however, our flows are not fully saturated with flux and appear cognizant of the higher saturation limit $\phi_{\rm BH} \approx 32$, reported in \cite{Curd2023} and \cite{Lowell2025}. 

This jet was not launched by the thin disk, unlike the jet in the thin-disk simulations by \cite{Zhang2025}. Rather, our jet originated with poloidal flux advected onto the hole during the earlier thick-disk/low-$\dot{M}/\dot{M}_{\rm Edd}$ epoch in our simulation (Figure~\ref{fig:time_evolution} in Appendix~\ref{sec:time_evolution}). The survival of the jet throughout the thin-disk phase remains an open question. In Appendix~\ref{sec:refinement}, we show a density feature that breaks through the wall of the jet, demonstrating that the integrity of the magnetized funnel is not absolute. However, this intrusion may not be the signature of a dying jet, but rather a generic outcome of the Kruskal-Schwarzschild instability at the jet interface, as is discussed in non-radiative simulations of jets \citep{Chatterjee2019} and recently, modeled with particle-in-cell simulations \citep{Groger2025}.

Throughout this Letter, we have discussed a transition radius at $r_T \approx 10 R_g$. This transition, while potentially mediated by magnetic pressure support, is thermal in nature and markedly different from the sharp magnetically mediated truncation reported in \cite{Liska2022_truncated} and studied in depth in Musoke et al. (2026, in prep.). The simulation reported here is at a significantly lower luminosity ($L/L_{\rm Edd} \approx 0.01$ instead of $L/L_{\rm Edd} \gtrsim 0.5$). Unlike magnetically truncated models, the \citetalias{Shakura1973} $\alpha$ parameter is reasonably flat with radius from $r \approx (3\text{--}20) R_g$. 

\section{Conclusion}

We have presented an extreme resolution (effective resolution $13056 \times 4608 \times 4096$), two-temperature radiation GRMHD model of a geometrically thin accretion disk feeding a hot, two-temperature corona around a rapidly spinning black hole. The bolometric luminosity of our flow is $L_{\rm bol}/L_{\rm Edd} \approx 0.01$, which is within the luminosity range where thermal disk emission is detected in hard-state X-ray binaries \citep{Miller2006}. 

Our simulation was initialized from a torus that produced a hot flow with a mass-accretion rate $\dot{M}/\dot{M}_{\rm Edd} \sim 10^{-8}$. Through rescaling the Coulomb cross-sections and opacities, we gradually raised $\dot{M}/\dot{M}_{\rm Edd}$ until Coulomb collisional coupling between hot ions and rapidly cooling electrons induced condensation of a cold ($T_i < 10^8$ K), thin disk out of the hot ($T_i \gtrsim 10^{11}$ K) inflow. 

We highlight the following results.
\begin{enumerate}
    \item Our thin-disk simulation shows a prominent and persistent relativistic radio jet (see magnetic-field line rendering in Figure~\ref{fig:volume_rendering}), which was launched through the accumulation of ordered poloidal magnetic flux during the early, thick-disk phase of our simulation. The electromagnetic power of the jet is $\dot{E}_{\rm jet} = 7.1 \times 10^{-3} L_{\rm Edd}$.
    \item The normalized horizon-penetrating magnetic flux in this simulation is $\phi_{\rm BH} \approx 25$, which is short of the thin-disk saturation limit of $\phi_{\rm BH} \approx 32$. We find no evidence for flux eruptions from the black hole into our thin disk (bottom panel of Figure~\ref{fig:timescales}). 
    \item Cold material extends down to $\approx 3 R_g$ in our simulation (see poloidal cuts in Figure~\ref{fig:volume_rendering}, and density and temperature profiles in Figure~\ref{fig:midplane_temperature_pressure}). Less than $\approx 1$\% (and closer to $\sim 0.1$\%) of the mass near the ISCO is contained within cold, one-temperature gas. None of the cold material near the ISCO is optically thick to electron scattering at this particular accretion rate, $\dot{M}/\dot{M}_{\rm Edd} \approx 5 \times 10^{-3}$. 
    \item Magnetic pressure exceeds gas thermal and radiation pressure at all radii $r < 30 R_g$; however, the hot phase ($T_i > 10^8$ K) plasma only becomes magnetically supported within a transition radius $r_T \approx 10 R_g$ (see pressure panels in Figure~\ref{fig:midplane_temperature_pressure}). Surface densities $\Sigma$ within this magnetically supported gas are low, approximately flat with radius, and imply that $\tau_{\rm es} = \kappa_{\rm es} \Sigma /2 \lesssim 1$ at all radii (see top panel of Figure~\ref{fig:timescales}). 
    \item Beyond $r \approx r_T$, the ion-electron temperature equilibration timescale due to Coulomb collisions $t_{\rm eq}$ is shorter than the thermal timescale $t_{\rm thm}$, while within $r_T$, $t_{\rm thm} \approx t_{\rm eq}$ (see third panel in Figure~\ref{fig:timescales}).
    \item Our corona is ``multiphase,'' with cold, one-temperature ($T \approx {\rm{few}} \times 10^7$ K) material embedded within hot, two-temperature ($T_i \gtrsim 10^{11}$ K; $T_e \gtrsim 10^9$ K) coronal plasma (see poloidal cuts in Figure~\ref{fig:volume_rendering}, and midplane cut of $T_i$ and temperature profiles in Figure~\ref{fig:midplane_temperature_pressure}).
    \item This corona coexists with a cold, but largely optically thin, disk, with a temperature $T \gtrsim 5 \times 10^6$~K (see temperature profiles in Figure~\ref{fig:midplane_temperature_pressure}). 
    \item The non-jetted emission rate as a function of radius agrees remarkably well with the \citetalias{Novikov1973} theoretical prediction beyond $r = 3 R_g$ (Figure~\ref{fig:coronal_heating_efficiency}).
    \item Enhanced emission within $3 R_g$ is clearly detected and originates entirely within coronal plasma (Figure~\ref{fig:coronal_heating_efficiency}). Our M1 radiation scheme assumes that most of the enhanced coronal emission within the ISCO will be swallowed by the black hole; however, raytracing calculations could prove otherwise. 
    \item Coronal emission is dominated by dissipation at the midplane; however, our coronae appear to be largely turbulent in nature (Figure~\ref{fig:Stresses_J2_Qrad} and \S\ref{sec:turbulent_corona}). We do not see signs of the midplane current sheet that features prominently in MADs \citep{Ripperda2022}, although some current sheet is present.
\end{enumerate}

Through preventing thermal collapse, magnetic pressure support stabilizes our simulated hot accretion flow at low surface densities within $r_T \approx 10 R_g$. Inefficient Coulomb collisions in this rarefied plasma allow the ion temperature to remain untethered to that of the electrons, thus maintaining the inner ``corona'' in a two-temperature state. Density inhomogeneities, particularly at the midplane, within this turbulent, hot flow enable the condensation of one-temperature ($T \sim 10^7$~K) disk material out of this hot flow, which forms a ``multiphase'' corona. At radii beyond $r_T$, Coulomb collisional cooling of the ions on a timescale $t_{\rm eq}$ less than the thermal time $t_{\rm thm}$ enables the formation of a cold ($T \sim 5 \times 10^6$ K), geometrically thin ($H_{\rho}/R \sim 10^{-2}$), magnetically supported disk. 

In this way, the magnetic pressure support afforded by the strong, but certainly not MAD-level, magnetic fields in our simulation enables a transition from a cold disk to a hot, multiphase, coronal flow. The thermodynamics of weak Coulomb collisions provide a mechanism to set $r_T$ in the observationally motivated, phenomenological model of \cite{Esin1997} without invoking the ``strong ADAF conjecture'' or relying on conductive evaporation of the disk \citep{Meyer1994, Liu1999, Cho2022, Bambic2024_Conduction}. Ordered fields with net-poloidal flux launch a powerful radio jet, while disordered, turbulent magnetic fields beyond the horizon of the black hole heat a luminous corona, which releases ${\approx} 87$\% of the escaping, non-jetted emission. 

Thus, our simulated accretion flow shares a number of observational qualities detected in the hard state of X-ray binaries. This work provides a crucial step toward physically motivated tests of black hole spin measurements \citep{Reynolds2021}, with broad implications for stellar evolution, black hole formation, gamma ray bursts, gravitational wave sources, and tests of general relativity \citep{Zdziarski2026}.

\begin{acknowledgements}

CJB is grateful for insightful conversations with Chris Reynolds, Eliot Quataert, Andy Fabian, and Ramesh Narayan. CJB is thankful to Christopher J. White for early code optimization advice. This research used resources from the Oak Ridge Leadership Computing Facility, which is a DOE Office of Science User Facility supported under Contract DE-AC05-00OR22725. An award of computer time was provided by the Innovative and Novel Computational Impact on Theory and Experiment (INCITE), and the OLCF Director’s Discretionary Allocation programs under award AST178. ML was supported by the NASA Hubble Fellowship Program fellowships, NSF grants AST-2407809 and AST-2606780, and NASA grant 80NSSC22K0817. CJB was supported by NASA grant 80NSSC22K0817.

\end{acknowledgements}

\begin{contribution}
C. J. Bambic designed and led the analysis, wrote all of the core analysis and visualization code, and wrote the manuscript. M.T.P. Liska wrote \textit{H-AMR}, performed the simulations over the course of more than 16 months on the \textit{Frontier} supercomputer, and contributed to the interpretation.
\end{contribution}

\section*{AI Disclosure}
\textit{H-AMR} was written by M. T. P. Liska. The analysis toolkit was written by C. J. Bambic in a C++/Cython/Python framework that leveraged MPI4py and OpenMP. The core analysis toolkit is publicly available \citep{Bambic2026_HAMR_Visualization} and was initially written without assistance from Large Language Models (LLMs). The raycasting method and field-line integrator used in Figure~1 was written in Python and accelerated with Numba by Open A.I.'s LLM \textit{Codex} and Anthropic's LLM \textit{Claude}, with close oversight from C.J. Bambic. Custom raycasters and field-line integrators were necessary to handle the upscaled, full-resolution data, which is ${\approx} 16$ TB for a single simulation dump. Data extraction was accelerated through C.J. Bambic working closely with \textit{Claude}. \textit{Claude} ran the final figure making scripts, assisted with gradients through AMR boundaries in Figure~\ref{fig:Stresses_J2_Qrad}, helped with formatting, and was used as a search engine for finding appropriate references to major results within the XRB literature. 

\software{NumPy \citep{numpy}, SciPy \citep{scipy}, Matplotlib \citep{matplotlib}, Numba \citep{numba}, Cython \citep{cython}, mpi4py \citep{mpi4py}, CUDA \citep{cuda}, MPI \citep{mpi}, OpenMP \citep{openmp}, HAMR\_Visualization \citep{Bambic2026_HAMR_Visualization}}

\appendix

\section{Simulation Evolution and Refinement Criterion} \label{sec:simulation_evolution}

\subsection{Time Evolution} \label{sec:time_evolution}

\begin{figure*}[!htb]
\hbox{
\psfig{figure=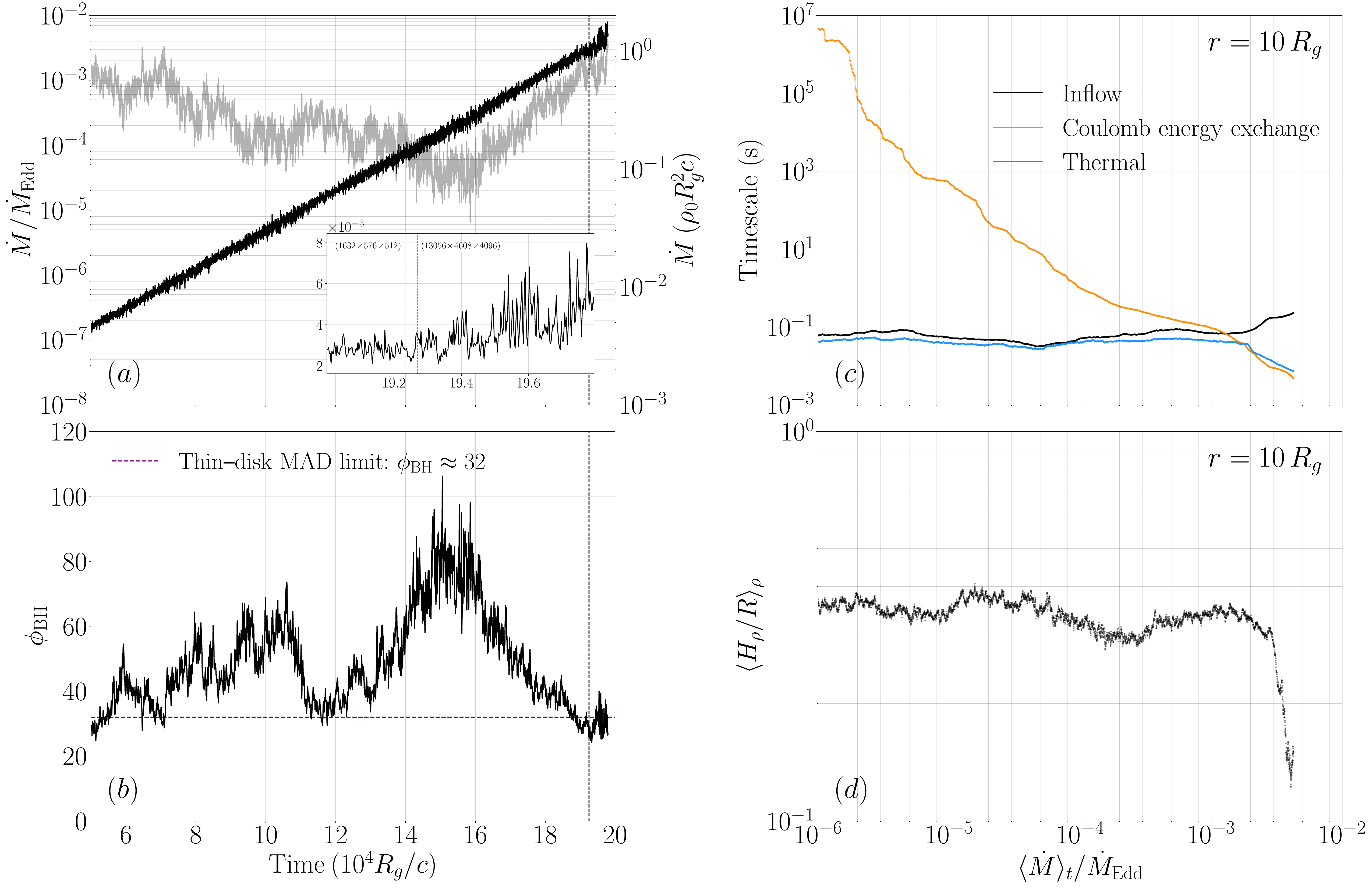, width=1.0\textwidth}
}
\caption{Evolution of the simulation in time (left column) and with respect to time-smoothed mass-accretion rate, $\langle \dot{M} \rangle_t/\dot{M}_{\rm Edd}$ (right column). (a) Time-evolution of the mass-accretion rate $\dot{M}$ normalized both to the Eddington rate ($\dot{M}_{\rm Edd}$; shown in black) and code units ($\rho_0 R_g^2 c$; shown in gray). The inset plot shows where AMR activates, increasing the refinement level to resolve the condensation of the thin disk. (b) Time-evolution of the dimensionless horizon-penetrating magnetic flux ($\phi_{\rm BH}$; Equation~\eqref{eq:magnetic_flux}). (c) Inflow (black), Coulomb energy exchange (orange), and thermal (blue) timescales (see Appendix~\ref{sec:definitions}) at $r = 10 R_g$ as a function of $\langle \dot{M} \rangle_t/\dot{M}_{\rm Edd}$. For our $M_{\rm BH} = 10 M_{\odot}$ black hole, 1 second $\approx 2 \times 10^4 R_g/c$. (d) Disk thickness as a function of $\langle \dot{M} \rangle_t/\dot{M}_{\rm Edd}$. Note that the thinning of the disk correlates well with the Coulomb energy exchange time dropping below the thermal timescale.
}
\label{fig:time_evolution}
\end{figure*}

Figure~\ref{fig:time_evolution} shows the time evolution of the mass-accretion rate through the horizon relative to the Eddington rate, $\dot{M}/\dot{M}_{\rm Edd}$, and the normalized horizon-penetrating magnetic flux, $\phi_{\rm BH}$. Throughout these appendices, we work in geometrized Lorentz-Heaviside units with $G = c = 1$ and factors of $\sqrt{4 \pi}$ absorbed into the fluid-frame magnetic-field 4-vector $b^{\mu}$, and the 3-vector magnetic field, $B^i$. We use $\sqrt{-g}$ to represent the metric Jacobian factor, where $g = {\rm{det}}(g_{\mu \nu})$ is the determinant of the Kerr metric, $g_{\mu \nu}$. 

The mass-accretion rate is defined,
\begin{equation} \label{eq:Mdot}
    \dot{M} (r) = -\int_{\sigma < 3} \rho u^r \sqrt{-g} d \theta d \varphi,
\end{equation}
while the horizon-penetrating magnetic flux is 
\begin{equation} \label{eq:magnetic_flux}
    \Phi_{\rm BH} = \frac{1}{2} \sqrt{4 \pi} \int_{r = R_H} |B^r| \sqrt{-g} d \theta d \varphi.
\end{equation}
Here, the notation $\sigma < 3$ means that we only include material where the relativistic magnetization parameter $\sigma \equiv b^2/\rho$ is below a threshold value of 3 (although, $\sigma < 1$ yields equivalent values) and $r = R_H$ implies that the integral is taken along the spherical horizon surface with radius $R_H/R_g = 1 + \sqrt{1-a^2}$. By introducing the factor of $\sqrt{4 \pi}/2$ and the absolute value on $B^r$ in Equation~\ref{eq:magnetic_flux}, we are adopting the convention used by \cite{Tchekhovskoy2011} and integrating over both the upper and lower hemispheres. The dimensionless magnetic flux $\phi_{\rm BH}$, which is defined
\begin{equation} \label{eq:phi_BH}
    \phi_{\rm BH} \equiv \frac{\Phi_{\rm BH}}{\sqrt{\langle \dot{M} \rangle_{\Delta t}}},
\end{equation}
is known to saturate at $\phi_{\rm BH} \approx 50$ for thick MADs. Here, the time-averaging operator $\langle ... \rangle_{\Delta t}$ is defined
\begin{equation} \label{eq:time_average}
    \langle q \rangle_{\Delta t} \equiv \frac{1}{\Delta t} \int_{t_i}^{t_i + \Delta t} q dt,
\end{equation}
where $t_i$ is some initial time. For calculating $\phi_{\rm BH}$ and calculating time-smoothed quantities like the inflow, Coulomb energy exchange, and orbital timescales in Figure~\ref{fig:time_evolution}, we use a sliding boxcar average over a timescale $\Delta t = 1.7 \times 10^4 R_g/c$. This timescale, approximately the e-folding time for $\dot{M}/\dot{M}_{\rm Edd}$, is slightly longer than the $\dot{M}$-doubling timescale of $t_{\rm dbl} = 10^4 R_g/c$, which helps suppress noise without significantly affecting the results. 

The continuous rescaling of the density scale $\rho_0$ ensures that $\dot{M}/\dot{M}_{\rm Edd}$ rises as an approximately constant powerlaw in time despite the non-monotonic evolution of the dimensionless $\dot{M}$ (gray curve in top left panel of Figure~\ref{fig:time_evolution}). This dimensionless $\dot{M}$ exhibits a gradual decrease of about an order of magnitude over a time span of ${\approx}10^5 R_g/c$, which corresponds to a rise in $\phi_{\rm BH}$. From $t=(12\text{--}15) \times 10^4 R_g/c$, $\phi_{\rm BH}$ grows to a peak value $\phi_{\rm BH} \gtrsim 10^2$, which is well in excess of the $\phi_{\rm BH} \approx 50$ saturation value expected for thick MADs. 

\begin{figure*}[!htb]
\hbox{
\psfig{figure=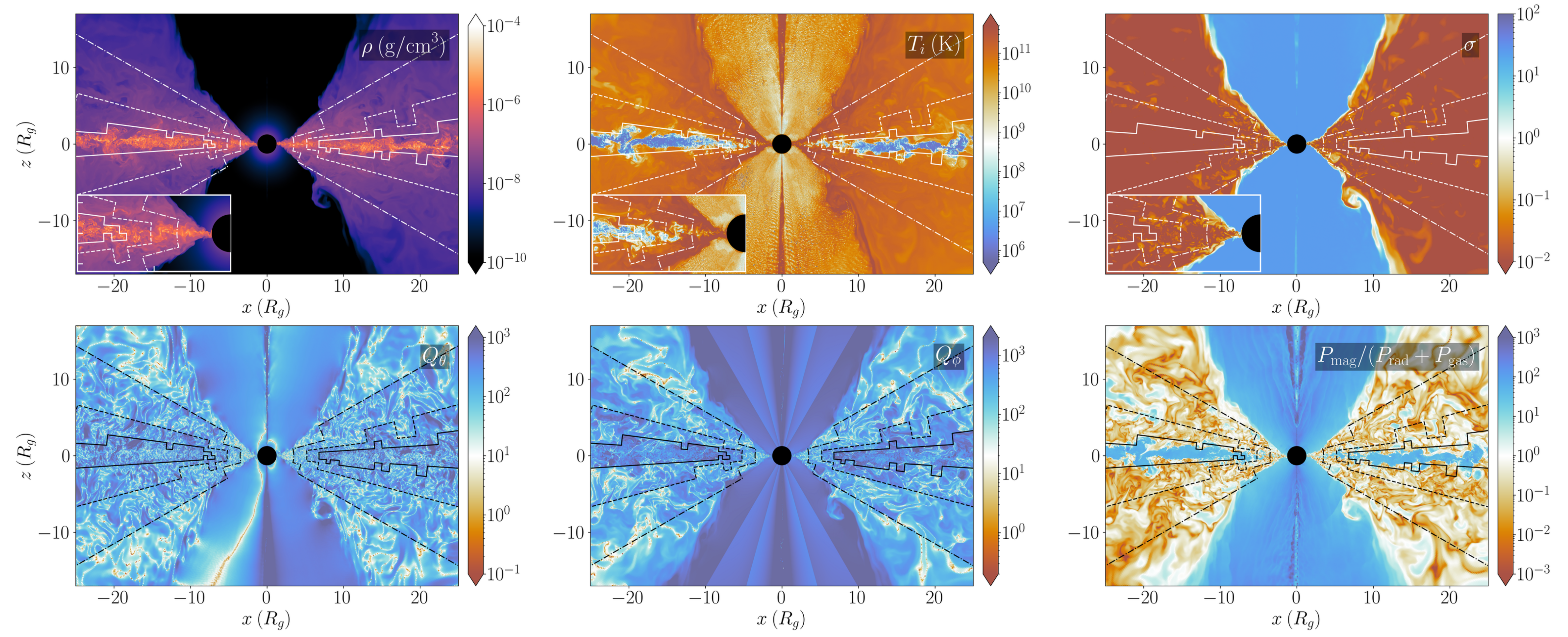, width=1.0\textwidth}
}
\caption{AMR layers used for our extreme-resolution simulation. Solid lines surround the most refined regions (level 3), dashed lines surround level 2, dot-dashed lines surround level 1, and the remainder of the domain is at refinement level 0. We find no clear evidence for artifacts caused by the refinement boundaries, and the transition radius from $r \approx (10\text{--}12) R_g$ does not appear to be a refinement artifact. MRI quality factors (bottom left and bottom center) are all above the threshold requirements set by \cite{Hawley2011} of $Q_{\theta}^{\rm crit} = 10$, and $Q_{\varphi}^{\rm crit} = 20$. The effects of our polar de-refinement, per the method introduced in \cite{Liska2018}. A density enhancement in the jet funnel is clearly visible near $z \approx 5 R_g$ and $R \approx 8 R_g$. This material has $P_{\rm mag}/(P_{\rm rad} + P_{\rm gas}) \sim \mathcal{O}(1)$ (bottom right panel), and is gas-pressure dominated.
}
\label{fig:AMR_layers}
\end{figure*}

Similarly high saturation values are found by G. Van Gerpen et al. (2026, in prep.) in an uncooled ideal GRMHD simulation that is initially SANE. The origin of this over-saturation is unclear. The flow presented in this Letter has a different poloidal flux distribution in the disk (flux is almost entirely concentrated on the hole) and rotation profile $\Omega (r)$ (see Appendix~\ref{sec:definitions}) when compared against ``standard MADs'' used in, e.g., the Event Horizon Telescope analysis \citep{EHT_MAD2019}. This oversaturation appears advantageous for producing a magnetically supported thin disk at these resolutions, especially since the dimensionless $\dot{M}$ rises by about an order of magnitude from $t = 1.5 \times 10^5 R_g/c$ until the simulation end time at $t = 1.98 \times 10^5 R_g/c$.

Following \citetalias{Liska2024}, the top right panel of Figure~\ref{fig:time_evolution} shows the relation between the inflow (black), Coulomb coupling/energy exchange (orange), and thermal (blue) timescales (see Appendix~\ref{sec:definitions}) as a function of time-smoothed $\langle \dot{M} \rangle_t/\dot{M}_{\rm Edd}$ at $r = 10 R_g$. The bottom right panel shows the disk thickness ($\langle H_{\rho}/R \rangle_{\rho}$) evolution with $\langle \dot{M} \rangle_t/\dot{M}_{\rm Edd}$. There is a precipitous drop in $H_{\rho}$ at $\langle \dot{M} \rangle_t / \dot{M}_{\rm Edd} \approx 3 \times 10^{-3}$, which correlates well with the $t_{\rm eq} = t_{\rm thm}$ crossing point. The collapse of the disk is thermodynamic in nature, and arises from Coulomb collisional cooling outpacing turbulent heating. Once the hot flow condenses sufficiently and becomes magnetically supported, Coulomb energy exchange and turbulent heating are in rough thermal balance. 

\subsection{Refinement Criterion} \label{sec:refinement}

To resolve the collapse, we activate up to four levels of AMR (counting the base level). Figure~\ref{fig:AMR_layers} shows the AMR levels produced during the simulation's evolution. We refine based on the total pressure scale height, $H_P$. Assuming that vertical force balance from thermal, radiation, and magnetic pressure produces a Gaussian density distribution, we introduce the vertical density moment definition of the scale height from \cite{Noble2009}, $H \equiv \sqrt{2/\pi} H_P$, where $H_P \equiv c_s/\Omega$. Here, $c_s$ is an effective isothermal sound speed that emerges from vertical force balance. We refine such that there are at least 15 zones over the angle $\theta_{P} =(H/R)$, or equivalently, $15 \sqrt{\pi/2} \approx 19$ zones per $H_P$.

The pressure scale height is defined as 
\begin{equation} \label{eq:pressure_scaleheight}
    H_{P} \equiv \frac{c_s}{\Omega} = \frac{1}{\Omega} \sqrt{\frac{P_{\rm gas} + P_{\rm rad} + P_{\rm mag}}{w}}.
\end{equation}
Here, the thermal pressure is 
\begin{equation} \label{eq:thermal_pressure}
    P_{\rm gas} = (\gamma_{\rm adi} - 1) \mathcal{E}_{\rm gas},
\end{equation}
where $\mathcal{E}_{\rm gas}$ is the internal energy density of the plasma, which we assume behaves like an ideal, non-relativistic gas with adiabatic index of $\gamma_{\rm adi} = 5/3$. The radiation pressure is
\begin{equation} \label{eq:radiation_pressure}
    P_{\rm rad} = \frac{1}{3} \mathcal{E}_{\rm rad},
\end{equation}
for the radiation energy density $\mathcal{E}_{\rm rad} = a_{\rm rad} T_{\rm rad}^4$, where $T_{\rm rad}$ is the radiation temperature and $a_{\rm rad}$ is the radiation constant. The magnetic pressure is
\begin{equation} \label{eq:magnetic_pressure}
    P_{\rm mag} = \frac{b^2}{2},
\end{equation}
where $b^2 = b_{\mu} b^{\mu}$, and the plasma enthalpy is 
\begin{equation} \label{eq:enthalpy}
    w = \rho + b^2 + \mathcal{E}_{\rm gas} + P_{\rm gas} + \mathcal{E}_{\rm rad}. 
\end{equation}
Because the disk collapses down to a magnetically dominated state, we find that including magnetic pressure in $H_P$ and setting the resolution threshold to ${\approx} 19$ zones per $H_P$ is sufficient to resolve the cold-phase density scale height, although the thermal and radiation scale heights may still be under-resolved.

Satisfying the Courant condition near the horizon requires a prohibitively small timestep in our logarithmic-in-radius grid. To reduce computational cost, we de-refine the grid at radii approaching $R_H$ by a factor of 2 in all directions at $r/R_g = 5.2$ and 3.5. We find no obvious artifacts in the density and temperature imposed by the AMR layers, or the LAT method (Figure~\ref{fig:AMR_layers}). 

For completeness, the MRI quality factors of \cite{Hawley2011} are given by
\begin{equation} \label{eq:MRI_quality_factors}
    Q_{\theta} = \frac{1}{\sqrt{g_{\theta \theta}}} \frac{\lambda^{\rm MRI}_{\theta}}{\Delta \theta}, \: Q_{\varphi} = \frac{1}{\sqrt{g_{\varphi \varphi}}} \frac{\lambda^{\rm MRI}_{\varphi}}{\Delta \varphi},
\end{equation}
where $\lambda^{\rm MRI}_{\theta}$ and $\lambda^{\rm MRI}_{\varphi}$ are the fastest growing wavelengths of the MRI in the $\theta$ and $\varphi$-directions, respectively. The relativistic \alf 3-velocity in the fluid frame is defined, 
\begin{equation} \label{eq:Alfven_velocity}
    v_A^i = \frac{b^i}{\sqrt{w}}.
\end{equation}
Strictly, the MRI wavelengths should be measured by constructing a locally orthonormal basis; however, we approximate this transformation for the \alf velocity with $v_A^{\hat{\theta}} = b^{\hat{\theta}} / \sqrt{w} = \sqrt{g_{\theta \theta}} b^{\theta} / \sqrt{w}$ and $v_A^{\hat{\varphi}} = b^{\hat{\varphi}} / \sqrt{w} = \sqrt{g_{\varphi \varphi}} b^{\varphi} / \sqrt{w}$. Similarly, the azimuthal 3-velocity is constructed as $u^{\hat{\varphi}} = \sqrt{g_{\varphi \varphi}} u^{\varphi}$ such that the local orbital frequency is $\hat{\Omega} = (u^{\hat{\varphi}}/u^{t})/\sqrt{g_{r r}}$. The fastest-growing wavelengths of the MRI are then approximately
\begin{equation} \label{eq:MRI_wavelength}
    \lambda^{\rm MRI}_{\theta} \equiv 2 \pi \frac{v_A^{\hat{\theta}}}{\hat{\Omega}}, \: \lambda^{\rm MRI}_{\varphi} \equiv 2 \pi \frac{v_A^{\hat{\varphi}}}{\hat{\Omega}}.
\end{equation}
Based on the above definitions in Figure~\ref{fig:AMR_layers}, all of our measured MRI quality factors are above the thresholds proposed by \cite{Hawley2011}, i.e., $Q_{\theta} \geq 10$ and $Q_{\varphi} \geq 20$. 

\begin{figure*}[!htb]
\hbox{
\psfig{figure=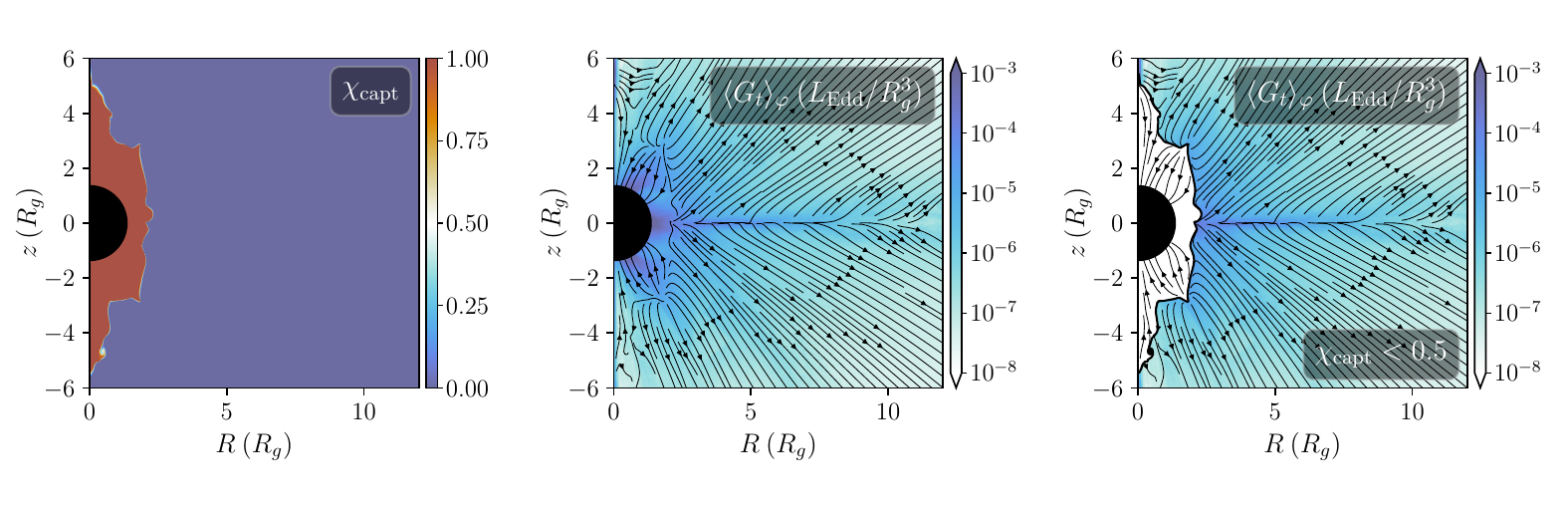, width=1.0\textwidth}
}
\caption{Demonstration of the radiation capture estimation method. Left: Indicator function for captured radiation based on solving the streamline equation (Equation~\eqref{eq:streamline_equation}). Center: Volumetric radiation emission rate based on the radiation source term in Equations~\eqref{eq:ion_entropy} and \eqref{eq:electron_entropy}. Right: Escaping contribution to volumetric radiation emission rate based on $\chi_{\rm capt} < 0.5$. Black streamlines show azimuthally averaged streamlines of the radiation energy flux, $\langle -R^{i}_t \rangle_{\varphi}$.
}
\label{fig:capture_demo}
\end{figure*}

\section{Emission Diagnostic and Capture Fraction Estimate} \label{sec:emission_diagnostics}

\subsection{Emission Rate} \label{sec:emission_rate}

Ion ($i$) and electron ($e$) entropy are evolved through
\begin{equation} \label{eq:ion_entropy}
    T_i \nabla_{\mu} n_i s_i u^{\mu} = \underbrace{ \left( 1 - \delta_e \right) q_{\rm visc}}_{\substack{\text{direct ion} \\ \text{heating}}} - \underbrace{q_{ie}}_{\substack{\text{energy} \\ \text{exchange}}},
\end{equation}
\begin{equation} \label{eq:electron_entropy}
    T_e \nabla_{\mu} n_e s_e u^{\mu} = \underbrace{\delta_e q_{\rm visc}}_{\substack{\text{direct electron} \\ \text{heating}}} + \underbrace{q_{ie}}_{\substack{\text{energy} \\ \text{exchange}}} + \underbrace{G_t}_{\substack{\text{radiation} \\ \text{source}}},
\end{equation}
where $n_i$ and $n_e$ are the ion and electron number densities, respectively, and $u^{\mu}$ is the fluid 4-velocity. Above, $\delta_e$ is the electron heating fraction and $\nabla_{\mu}$ is the covariant derivative. We adopt the electron heating fraction from \cite{Chael2019}, which is an approximation to the energy partitioning found by \cite{Rowan2017} in two-dimensional particle-in-cell simulations of magnetic reconnection.

Following the method introduced by \cite{Ressler2015}, passive scalar entropies $s_{e,i}$ for the electrons and ions (see Equation 12 in \cite{Sadowski2017}) are first evolved without the viscous heating ($q_{\rm visc}$), Coulomb energy exchange ($q_{ie}$), or radiation source ($G_t$) terms to measure the adiabatic contribution to the change in electron/ion thermal energy. These adiabatic contributions are subtracted off from the total change in energy to estimate the irreversible ``viscous'' heating rate, $q_{\rm visc}$. This ``heating diagnostic'' is known to be noisy \citep{Ressler2017}. Unresolved dissipation in a finite-volume grid code that lacks explicit transport effects (viscosity, resistivity, and thermal conductivity) is inherently due to truncation error at the grid scale. When averaged over a sufficiently large volume in a steady state system, this dissipation is sign definite, but on a cell-by-cell basis, it can become negative. Slope limiters at steep gradients, numerical mixing at contact discontinuities, and floors within and near high-$\sigma$ regions all contribute to noise in this dissipation diagnostic. Thus, we do not directly interpret the ``heating rate'' in our simulations from this diagnostic. 

Instead, to measure the coronal emission, we leverage the radiation 4-force $G^{\mu}$, which acts as a source term to the conservation equation for radiation stress-energy, $\nabla_{\mu} R^{\mu}_{\nu} = -G_{\nu}$. Adopting the notation of \cite{Sadowski2017} where the $\hat{}$ symbol indicates the frame co-moving with the fluid at 4-velocity $u^{\mu}$, the time-component of the radiation source term can be decomposed into
\begin{equation} \label{eq:radiative_source_term}
    \widehat{G}^t = \widehat{G}^{t}_{\rm abs} - \widehat{G}^{t}_{\rm emi} - \widehat{G}^{t}_{\rm Compt},
\end{equation}
which represent absorption (abs), emission (emi), and Compton (Compt)-based energy exchange between the thermal gas and radiation field, respectively. We find that the post-processed synchrotron emission and absorption coefficients are unreliable measures of the true net synchrotron emission rate. The 32-bit floating point precision of our data outputs for electron temperature $T_e$ and radiation energy density $\mathcal{E}_{\rm rad}$, which was chosen to keep the memory footprint of our exascale simulations manageable, is insufficient to assess the net emission rate reliably. Thus, we only measure the invariant radiative source term $G_t$, and we do not distinguish among Compton, synchrotron, free-free, etc. losses.

\subsection{Floor Tracers and Corona Definition} \label{sec:tracers}

Emission from the jet funnel is almost entirely set by the injection of material at the floor density $\rho_{\rm floor}$. There are four floors/ceilings that inject mass/energy: (1) a radially dependent density floor $\rho_{\rm floor}/\rho_0 = {\rm{max}}\left(10^{-7} (r/R_g)^{-2}, 10^{-22} \right)$, where $\rho_0$ is the (variable) density scale, (2) a hard ceiling on $\sigma \equiv b^2/\rho$ with $\sigma_{\rm max} = 25$, where $b^2 \equiv b_{\mu} b^{\mu}$, (3) a total internal plus radiation energy floor that keeps $\mathcal{E}_{\rm gas} + \mathcal{E}_{\rm rad} \geq {\rm{max}} \left( 10^{-9} (r/R_g)^{-10/3}, b^2/750 \right)$, where $\mathcal{E}_{\rm gas}$ and $\mathcal{E}_{\rm rad}$ are the gas internal and radiation energy densities, respectively, a hard ceiling on the energy per mass $\left( \mathcal{E}_{\rm gas} + \mathcal{E}_{\rm rad} \right)/\rho \leq 150$, and (4) a hard ceiling on the Lorentz factor $\gamma \equiv u^t/\sqrt{-g^{tt}} \leq 80$, where $g^{tt}$ is the $t\text{--}t$ component of the inverse metric, $g^{\mu \nu}$. When a floor is triggered, mass is injected in the drift frame of the plasma \citep{Ressler2017}. 

Because energy injected into the domain adds to the invariant source term $G_t$, we use passive-scalar tracer fluids that are injected with unfloored disk plasma ($\chi_{\rm disk}$) and wherever the density floor fires ($\chi_{\rm floor}$) to filter out contributions to the radiation field that might originate from floored material. These tracers are evolved according to
\begin{equation} \label{eq:tracer_evolution}
    \nabla_{\mu} \chi_i \rho u^{\mu} = \mathcal{S}(\chi_i, \rho, \rho_{\rm floor}).
\end{equation}
Here $\mathcal{S}(\chi_i)$ is a source term that is triggered whenever one of the floor or ceiling criteria listed above is met. During floor injection of an amount $\Delta \rho$ such that $\rho_{\rm new} = \rho_{\rm old} + \Delta \rho$, we set $\chi_{\rm disk} \rightarrow (\rho_{\rm old}/\rho_{\rm new}) \chi_{\rm disk}$ and $\chi_{\rm floor} \rightarrow (1 + \Delta \rho / \rho_{\rm new}) \chi_{\rm floor}$ such that $\chi_{\rm disk} + \chi_{\rm floor} = 1$. 

We define the ``ion fraction'' as $\chi_{\rm ion} \equiv 1 - \chi_{\rm floor}/\chi_{\rm disk}$, for $\chi_{\rm disk} > \chi_{\rm floor}$. The word ``ion'' is chosen to imply that the plasma is likely comprised of ion-electron plasma that comes from the disk, rather than pairs produced from photon-photon pair production in regions where the physical density would be below the floor density. Note that the true fraction would add $\chi_{\rm floor}$ to $\chi_{\rm disk}$ in the denominator for $\chi_{\rm ion}$. Our definition deliberately under-weights zones where significant floor material is mixed in. Generally, we find that only ${\approx}5$\% of $L_{i\text{--}e}$ emerges from plasma with $\chi_{\rm ion} < 0.99$, so our emission rates and coronal heating fraction do not depend sensitively on our choice of the ion fraction so long as all material with $\chi_{\rm floor} > \chi_{\rm disk}$ is omitted. 

Since we do not raytrace this simulation, we define coronal plasma based on the optical depth to electron scattering $\tau_{\rm es}$ and the ion temperature $T_i$. We consider any plasma with $T_i > 10^9$ K to be corona, and we count optically thin material with $\tau_{\rm es} < 1$ and $T_i > 10^{8}$ K to be corona. This choice is conservative since in 99\% of the volume, plasma with $T_i > 10^{8}$ K is two-temperature and subject to thermally unstable ion heating. We find no material with $\tau_{\rm es} > 1$ and $10^8$ K $< T_i < 10^9$ K, so our plasma occupies two distinct hot and cold branches at these accretion rates. 

\subsection{Capture Fraction Estimate} \label{sec:capture_fraction}

The radiation stress-energy tensor $R^{\mu}_{\nu}$ obeys the conservation equation
\begin{equation} \label{eq:radiation_stress_energy_conservation}
    \nabla_{\mu} R^{\mu}_{\nu} = -G_{\nu},
\end{equation}
where $F^{\mu}_{\rm rad} = -R^{\mu}_{\nu} \xi^{\nu}_{(t)} = -R^{\mu}_{t}$ is the radiation energy flux 4-vector and $\xi^{\nu}_{(t)} \equiv \partial_t$ is the timelike Killing vector. In a steady state, this energy flux should satisfy a Gauss's law,
\begin{equation} \label{eq:Gauss_law}
    \oiint -R^{i}_{\nu} \xi^{\nu}_{(t)} d \Sigma_{i} = \iiint G_t \sqrt{-g} d^3 x - \mathcal{C}_{\rm BH} \left( R^{i}_{t} \right), 
\end{equation}
where the 3-surface element $\Sigma_i = \delta^{r}_{i} \sqrt{-g} d \theta d \varphi$ and $\mathcal{C}_{\rm BH}$ is a sink term representing the radiation energy flux ``captured'' ($\mathcal{C}$) by the black hole. In our test volume from the black hole's horizon at $R_H/R_g = 1 + \sqrt{1-a^2}$ to 30$R_g$, we find that this equation is obeyed up to ${\approx}1$\% error over our measurement window of $\Delta t = 175 R_g/c$, with a small error due to the time derivative of $R^t_t$, which we dropped on the assumption that the system is in a steady state. In units where $L_{-3} \equiv 10^{-3} L_{\rm Edd}$, the radiation source term generates $L_{\rm src} = 9.36 L_{-3}$, of which $L_{\rm capt} = 4.31 L_{-3}$ enters the horizon and $L_{\rm esc} = 4.95 L_{-3}$ leaves as an energy flux through the sphere at $r = 30 R_g$. 

While this method works well over a test volume, it provides no information as to \textit{where} escaping or captured radiation was generated. Our radiation transport scheme uses the M1 closure approximation for the radiation pressure tensor \citep{Levermore1984}, and thus treats the radiation field as a collisional fluid. This approximation introduces artificial ``collisions'' between converging radiation beams that can redirect energy fluxes. Even in optically thin plasma, initially ingoing radiation beams can be re-directed through radiation collisions toward either the hole or escape at large radii. 

We thus estimate the fraction of radiation captured by the black hole via the azimuthally averaged radiation energy flux streamlines ($\langle -R^{i}_{t} \rangle_{\varphi}$), which are shown in the center panel of Figure~\ref{fig:capture_demo}. Initially, we attempted to trace these streamlines from the horizon back to their origin point; however, we found that energy fluxes close together on the horizon could diverge significantly over 1-2$R_g$ and an impractical number of streamline samples were required. Further, the radiation field exhibits critical point behavior similar to a fluid, forming radiation energy flux ``vortices,'' particularly in the jet region (see structure at $R < R_g$ and $z \sim 5 R_g$ in the left panel of Figure~\ref{fig:capture_demo}). 

For the sake of computational expediency, we introduce an indicator function $\chi_{\rm capt}$ that is defined to be ``1'' on the horizon (i.e., where the radiation is ``captured'') and ``0'' where the radiation escapes at large radius. We then write the time-steady, azimuthally averaged equation for the captured radiation energy flux as 
\begin{equation} \label{eq:captured_radiation_conservation}
    \nabla \bcdot \chi_{\rm capt} \langle \boldsymbol{F}_{\rm rad} \rangle_{\varphi} = \chi_{\rm capt} \langle G_t \rangle_{\varphi}.
\end{equation}
Expanding this equation yields,
\begin{equation} \label{eq:streamline_equation}
    \langle \boldsymbol{F}_{\rm rad} \rangle_{\varphi} \bcdot \nabla \chi_{\rm capt}  + \underbrace{\chi_{\rm capt} \nabla \bcdot \langle \boldsymbol{F}_{\rm rad} \rangle_{\varphi}
    = \chi_{\rm capt} \langle G_t \rangle_{\varphi}}_{= 0},
\end{equation}
where the final two terms vanish due to the conservation of radiation stress-energy (Equation~\ref{eq:radiation_stress_energy_conservation}). Thus, Equation~\ref{eq:streamline_equation} is a statement that the indicator function $\chi_{\rm capt}$ is conserved along radiation energy flux streamlines. We then use a sparse linear solve with direct lower-upper (LU) factorization to solve the streamline equation (see e.g., \cite{Lie2019} Chapter 13, although this method is fairly standard in computational fluid dynamics). Figure~\ref{fig:capture_demo} shows the results of this method. Generally, $\chi_{\rm capt}$ exhibits a sharp boundary between 0 and 1, which produces a well-defined stagnation surface separating radiation flowing into the hole from that escaping. 

The total luminosity is $L \equiv \int (dL/dr) dr$, where 
\begin{equation} \label{eq:luminosity_per_radius}
    \frac{d L}{dr} (r) = \int G_t \sqrt{-g} d \theta d\varphi,
\end{equation}
is the luminosity per radius and 
\begin{equation} \label{eq:ie_luminosity_per_radius}
    \frac{d L_{i\text{--}e}}{dr} (r) = \int \chi_{\rm ion} G_t \sqrt{-g} d \theta d\varphi,
\end{equation}
is the ion-electron emission rate per radius. Dashed curves in Figure~\ref{fig:coronal_heating_efficiency} show this contribution to the luminosity budget. To obtain the solid curves, which measure the amount of escaping emission, we apply $G_t \rightarrow f_{\rm esc} G_t$, where $f_{\rm esc} = 1$ if $\chi_{\rm capt} < 0.5$ and 0 otherwise. Normalizing the luminosity per radius as $d \eta /dr \equiv (1/\langle \dot{M} c^2 \rangle_t) (d L/ dr)$ yields the curves in Figure~\ref{fig:coronal_heating_efficiency}. We only report the coronal heating efficiency over a very narrow range of the simulation runtime, $\Delta t = 175 R_g/c$, since tracer fluids for the floored vs. disk plasma and the radiative source term were only output during that narrow range of times. 

This method is only approximate. The true radiation flux through the $r = 30 R_g$ sphere sets the escaping luminosity $L_{\rm esc} = 4.95 L_{-3}$, while the method finds ``escaping'' radiation generated at a rate $L_{\rm src, esc} = 5.14 L_{-3}$, which is a 3.7\% error. While some of this error is likely contained in the time-derivative term in Equation~\ref{eq:radiation_stress_energy_conservation}, smearing at the stagnation surface can contribute to the error as well. We find that setting the escaping threshold to $\chi_{\rm capt} < 0.01$ or $\chi_{\rm capt} < 0.99$ produces a luminosity range of $L_{\rm src, esc} = (5.07\text{--}5.21) L_{-3}$, which is ${\approx}1.3$\% error. Our choice of escaping threshold has no appreciable effect on the results. Ultimately, raytracing calculations, free of the assumptions and limitations of the M1 closure, are necessary to evaluate the true fraction of coronal radiation that reaches a distant observer. 

\section{Definitions of Thermodynamic Quantities, Magnetic Fluxes, and Timescales} \label{sec:definitions}

We have introduced multiple averaging procedures in this Letter. The azimuthal average $\langle ... \rangle_{\varphi}$ applied to a quantity $q$ is defined
\begin{equation} \label{eq:phi_average}
    \langle q \rangle_{\varphi} \equiv \frac{\int q \sqrt{-g} d \varphi}{\int \sqrt{-g} d \varphi}.
\end{equation}
Density-weighted averages over radial shells used to produce profiles in Figures~\ref{fig:midplane_temperature_pressure} and \ref{fig:timescales} are defined
\begin{equation} \label{eq:density_weighting}
    \langle q \rangle_{\rho} \equiv \frac{\int_{\sigma < 3} q \rho \sqrt{-g} d \theta d \varphi}{\int_{\sigma < 3} \rho \sqrt{-g} d \theta d \varphi},
\end{equation}
and the surface density is defined
\begin{equation} \label{eq:surface_density}
    \Sigma = \frac{1}{2 \pi r^2} \int_{\sigma < 3} \rho \sqrt{-g} d \theta d \varphi.
\end{equation}
The disk thickness $H_{\rho}/R$ is defined based on the density scale height $H_{\rho}$ according to 
\begin{equation} \label{eq:density_scaleheight}
    \langle H_{\rho}/R \rangle_{\rho} = \langle \left( \theta - \pi/2 \right)^2 \rangle_{\rho}.
\end{equation}
Note that when dividing material up by hot and cold phase, we apply the selection of material to both the numerator and the denominator of Equation~\ref{eq:density_weighting}.

Timescales in the third panel of Figure~\ref{fig:timescales} are calculated over the bound surface defined as the surface with zero Bernoulli parameter according to \cite{Zhang2025}. We follow their example for many of these definitions and repeat them here only to keep the Letter self-contained. The Bernoulli parameter is defined
\begin{equation} \label{eq:Bernoulli}
    {\rm{Be}} \equiv -w u_t - 1,
\end{equation}
where $w$ is the plasma enthalpy from Equation~\ref{eq:enthalpy}. Unlike \cite{Kaaz2025} and \cite{Zhang2026_SuperEddington}, we do not omit the radiation energy density in optically thin plasma; although, because radiation pressure is entirely negligible near and beyond the zero-Bernoulli surface, this choice has no effect on our results. 

The average over gravitationally bound plasma is defined
\begin{equation} \label{eq:zero_Bernoulli surface}
    \langle q \rangle_{{ \langle \mathrm{Be} \rangle_{\varphi t}} < 0} \equiv \frac{\int \langle q \rangle_{\varphi t} (\langle {\mathrm{Be}} \rangle_{\varphi t} < 0) \sqrt{-g} d \theta}{\int (\langle {\mathrm{Be}} \rangle_{\varphi t} < 0) \sqrt{-g} d \theta},
\end{equation}
where the notation $\langle ... \rangle_{ \langle{\rm{Be}}\rangle_{t \varphi} < 0}$ refers to plasma within the time and azimuthally averaged zero-Bernoulli surface.  Leveraging this definition, we define the inflow timescale (black curve in the third panel of Figure~\ref{fig:timescales}) as
\begin{equation} \label{eq:inflow_timescale}
    t_{\rm inf} \equiv \frac{r}{v^r} = r \frac{\langle w u^t \rangle_{{ \langle \mathrm{Be} \rangle_{\varphi t}} < 0}}{\langle w u^r \rangle_{{ \langle \mathrm{Be} \rangle_{\varphi t}} < 0}}.
\end{equation}
The Coulomb energy exchange timescale (orange curve in the third panel of Figure~\ref{fig:timescales}) is
\begin{equation} \label{eq:Coulomb_timescale}
    t_{ie} \equiv \frac{\langle \mathcal{E}_{\rm ion} - \mathcal{E}_{\rm elc} \rangle_{(\langle \rm{Be} \rangle_{\varphi t} < 0)}}{\langle q_{ie} \rangle_{(\langle \rm{Be} \rangle_{\varphi t} < 0)}},
\end{equation}
where we use Equation (20) from \cite{Sadowski2017} for the \cite{Stepney1983} Coulomb energy-exchange rate, $q_{ie}$. We include the Coulomb logarithm and the Bessel function terms, including the approximation used by \cite{Sadowski2017}. Thus, the post-processing analysis matches the energy-exchange rate used by the \textit{H-AMR} code. The ion and electron internal energy densities are given by
\begin{equation} \label{eq:ion_electron_energy_density}
    \mathcal{E}_{i,e} \equiv \frac{1}{\gamma_{\rm adi} - 1} \frac{\rho}{\mu_{i,e} m_p} k_{\rm B} T_{i,e},
\end{equation}
and the radiative cooling time (blue curve in the third panel of Figure~\ref{fig:timescales}) is defined by
\begin{equation} \label{eq:cooling_timescale}
    t_{\rm cool} \equiv \frac{\langle \mathcal{E}_e \rangle_{(\langle \rm{Be} \rangle_{\varphi t} < 0)}}{\langle G_t \rangle_{(\langle \rm{Be} \rangle_{\varphi t} < 0)}}.
\end{equation} 
Finally, the thermal time (green curve in third panel of Figure~\ref{fig:timescales}) is defined based on the total Maxwell stress $\mathcal{T}^{r}_{\varphi, \: \rm{Max}} \equiv -b^{\hat{r}} b_{\hat{\varphi}}$, where we decompose this stress into mean and turbulent parts for Figure~\ref{fig:Stresses_J2_Qrad},
\begin{equation} \label{eq:Maxwell_stress}
    \mathcal{T}^{r}_{\varphi, \: \rm{Max}} = \underbrace{- \langle b^{\hat{r}} \rangle_{\varphi t} \langle b_{\hat{\varphi}} \rangle_{\varphi t}}_{\rm mean} + \underbrace{-b^{\hat{r}} b_{\hat{\varphi}} - \left( - \langle b^{\hat{r}} \rangle_{\varphi t} \langle b_{\hat{\varphi}} \rangle_{\varphi t} \right)}_{\rm turbulent}.
\end{equation}
Note that the $\hat{}$ symbols applied to the indices here refer to a flat-space transformation $b^{\hat{r}} = r b^1$ and $b_{\hat{\varphi}} = (1/r) g_{3 \mu} b^{\mu}$, where $(x^0, x^1, x^2, x^3)$ is the coordinate basis used by \textit{H-AMR}. While strictly the Maxwell stress should be measured in an orbiting orthonormal tetrad frame, \cite{Zhang2026} find no significant difference when using the simplified flat-space approximation used here. The \citetalias{Shakura1973} $\alpha$-parameter is then
\begin{equation} \label{eq:alpha}
    \alpha_{\rm Max} \equiv \frac{\mathcal{T}^{r}_{\varphi, \: \rm{Max}}}{P_{\rm gas} + P_{\rm rad}}, 
\end{equation}
and the thermal time is 
\begin{equation} \label{eq:thermal_time}
    t_{\rm thm} \equiv \frac{1}{\alpha_{\rm Max} \Omega} = \frac{1}{\Omega} \frac{\langle P_{\rm rad} + P_{\rm gas} \rangle_{\varphi H t}}{\langle \mathcal{T}^{r}_{\varphi, \: \rm{Max}} \rangle_{{ \langle \mathrm{Be} \rangle_{\varphi t}} < 0}},
\end{equation}
where the subscript ``$_{H}$'' refers to an average over the density scale height, $H_{\rho}$, and
\begin{equation} \label{eq:Omega}
    \Omega \equiv \Big< \frac{u^{\varphi}}{u^t} \Big>_{\rho},
\end{equation}
is the orbital frequency. Note that all timescales are measured by the observer at infinity, not the fluid-frame observer as in \citetalias{Liska2024}.

Radial profiles in Figures~\ref{fig:midplane_temperature_pressure} and \ref{fig:timescales} are calculated over a time interval $\Delta t= 150 R_g/c$ at the very end of the simulation evolution shown in~\ref{fig:time_evolution}. By construction, the rescaling method employed in this work does not enable a clean time-average over a long interval, and some amount of relaxation and further formation---although not likely enough to produce significant optically thick material in the multiphase corona---is still taking place. 

For the bottom panel of the midplane magnetic flux profile presented in Figure~\ref{fig:timescales}, we use the definition introduced by \cite{Begelman2022},
\begin{equation} \label{eq:Phi_mid}
  \Phi_{\rm mid}(r,t) \equiv r \int_0^{2\pi} B^\theta \sqrt{-g}\; d\phi \,\bigg|_{\theta = \pi/2},
\end{equation}
which is normalized similarly to Equation~\eqref{eq:magnetic_flux} \citep{Tchekhovskoy2011},
\begin{equation} \label{eq:phi_mid}
  \phi_{\rm mid}(r) \equiv -\frac{\langle \Phi_{\rm mid} \rangle_t}
  {\sqrt{\langle \dot{M} \rangle_t}}.
\end{equation}
Finally, in Figure~\ref{fig:Stresses_J2_Qrad}, we present the 3-vector spatial current density, which is defined
\begin{equation} \label{eq:current_density}
    J^i \equiv \nabla_{j} F^{ij},
\end{equation}
where $F^{ij} = b^i u^j - b^j u^i$ is the spatial part of the electromagnetic field-strength tensor. Note that the 4-current is a 4-vector, so calculating $J^{\mu} = \nabla_{\nu} F^{\mu \nu}$ requires time-derivatives to be calculated on the velocity and magnetic fields. Since our data is not output at a high enough cadence for these time derivatives to be reliable, we restrict ourselves to a purely spatial approximation for the 3-current. In fast-moving plasma, particularly near the horizon, the displacement current is significant; however, we only use the 3-current density squared $J^2 = J_i J^i$ as a rough proxy for dissipation in Figure~\ref{fig:Stresses_J2_Qrad}. A true heating rate \textit{cannot} be estimated from $J^2$, and we focus on the emission rate predicted by our code, $\langle G \rangle_{\varphi t}$ when making quantitative statements about where coronal heating/emission takes place. 

\bibliography{refs}{}

@ARTICLE{Hankla2025,
       author = {{Hankla}, Amelia M. and {Dexter}, Jason and {Scepi}, Nicolas},
        title = "{The inner structure and thermodynamics of thin accretion discs}",
      journal = {\mnras},
         year = 2025,
        month = aug,
       volume = {541},
       number = {4},
        pages = {3184-3197},
          doi = {10.1093/mnras/staf1169},
archivePrefix = {arXiv},
       eprint = {2504.21207},
 primaryClass = {astro-ph.HE},
       adsurl = {https://ui.adsabs.harvard.edu/abs/2025MNRAS.541.3184H}
}

@ARTICLE{Bowyer1965,
       author = {{Bowyer}, S. and {Byram}, E.~T. and {Chubb}, T.~A. and {Friedman}, H.},
        title = "{Cosmic X-ray Sources}",
      journal = {Science},
         year = 1965,
        month = jan,
       volume = {147},
       number = {3656},
        pages = {394-398},
          doi = {10.1126/science.147.3656.394},
       adsurl = {https://ui.adsabs.harvard.edu/abs/1965Sci...147..394B}
}

@ARTICLE{Shakura1973,
       author = {{Shakura}, N.~I. and {Sunyaev}, R.~A.},
        title = "{Black holes in binary systems. Observational appearance.}",
      journal = {\aap},
         year = 1973,
        month = jan,
       volume = {24},
        pages = {337-355},
       adsurl = {https://ui.adsabs.harvard.edu/abs/1973A&A....24..337S}
}

@INPROCEEDINGS{Novikov1973,
       author = {{Novikov}, I.~D. and {Thorne}, K.~S.},
        title = "{Astrophysics of black holes.}",
    booktitle = {Black Holes (Les Astres Occlus)},
         year = 1973,
        month = jan,
        pages = {343-450},
       adsurl = {https://ui.adsabs.harvard.edu/abs/1973blho.conf..343N}
}

@ARTICLE{Thorne1975,
       author = {{Thorne}, K.~S. and {Price}, R.~H.},
        title = "{Cygnus X-1: an interpretation of the spectrum and its variability.}",
      journal = {\apjl},
         year = 1975,
        month = feb,
       volume = {195},
        pages = {L101-L105},
          doi = {10.1086/181720},
       adsurl = {https://ui.adsabs.harvard.edu/abs/1975ApJ...195L.101T}
}

@ARTICLE{Shapiro1976,
       author = {{Shapiro}, S.~L. and {Lightman}, A.~P. and {Eardley}, D.~M.},
        title = "{A two-temperature accretion disk model for Cygnus X-1: structure and spectrum.}",
      journal = {\apj},
         year = 1976,
        month = feb,
       volume = {204},
        pages = {187-199},
          doi = {10.1086/154162},
       adsurl = {https://ui.adsabs.harvard.edu/abs/1976ApJ...204..187S}
}

@ARTICLE{Lightman1974_instability,
       author = {{Lightman}, Alan P. and {Eardley}, Douglas M.},
        title = "{Black Holes in Binary Systems: Instability of Disk Accretion}",
      journal = {\apjl},
         year = 1974,
        month = jan,
       volume = {187},
        pages = {L1},
          doi = {10.1086/181377},
       adsurl = {https://ui.adsabs.harvard.edu/abs/1974ApJ...187L...1L}
}

@ARTICLE{Pringle1976,
       author = {{Pringle}, J.~E.},
        title = "{Thermal instabilities in accretion discs.}",
      journal = {\mnras},
         year = 1976,
        month = oct,
       volume = {177},
        pages = {65-71},
          doi = {10.1093/mnras/177.1.65},
       adsurl = {https://ui.adsabs.harvard.edu/abs/1976MNRAS.177...65P}
}

@ARTICLE{Shakura1976,
       author = {{Shakura}, N.~I. and {Sunyaev}, R.~A.},
        title = "{A theory of the instability of disk accretion on to black holes and the variability of binary X-ray sources, galactic nuclei and quasars.}",
      journal = {\mnras},
         year = 1976,
        month = jun,
       volume = {175},
        pages = {613-632},
          doi = {10.1093/mnras/175.3.613},
       adsurl = {https://ui.adsabs.harvard.edu/abs/1976MNRAS.175..613S}
}

@ARTICLE{Liang1977,
       author = {{Liang}, E.~P.~T. and {Price}, R.~H.},
        title = "{Accretion disk coronae and Cygnus X-1.}",
      journal = {\apj},
         year = 1977,
        month = nov,
       volume = {218},
        pages = {247-252},
          doi = {10.1086/155677},
       adsurl = {https://ui.adsabs.harvard.edu/abs/1977ApJ...218..247L}
}

@ARTICLE{BisnovatyiKogan1977,
       author = {{Bisnovatyi-Kogan}, G.~S. and {Blinnikov}, S.~I.},
        title = "{Disk accretion onto a black hole at subcritical luminosity.}",
      journal = {\aap},
         year = 1977,
        month = jul,
       volume = {59},
        pages = {111-125},
       adsurl = {https://ui.adsabs.harvard.edu/abs/1977A&A....59..111B}
}

@ARTICLE{Esin1997,
       author = {{Esin}, Ann A. and {McClintock}, Jeffrey E. and {Narayan}, Ramesh},
        title = "{Advection-Dominated Accretion and the Spectral States of Black Hole X-Ray Binaries: Application to Nova Muscae 1991}",
      journal = {\apj},
         year = 1997,
        month = nov,
       volume = {489},
       number = {2},
        pages = {865-889},
          doi = {10.1086/304829},
archivePrefix = {arXiv},
       eprint = {astro-ph/9705237},
 primaryClass = {astro-ph},
       adsurl = {https://ui.adsabs.harvard.edu/abs/1997ApJ...489..865E}
}

@ARTICLE{Mishra2020,
       author = {{Mishra}, Bhupendra and {Begelman}, Mitchell C. and {Armitage}, Philip J. and {Simon}, Jacob B.},
        title = "{Strongly magnetized accretion discs: structure and accretion from global magnetohydrodynamic simulations}",
      journal = {\mnras},
         year = 2020,
        month = feb,
       volume = {492},
       number = {2},
        pages = {1855-1868},
          doi = {10.1093/mnras/stz3572},
archivePrefix = {arXiv},
       eprint = {1907.08995},
 primaryClass = {astro-ph.HE},
       adsurl = {https://ui.adsabs.harvard.edu/abs/2020MNRAS.492.1855M}
}

@ARTICLE{Jiang2019,
       author = {{Jiang}, Yan-Fei and {Blaes}, Omer and {Stone}, James M. and {Davis}, Shane W.},
        title = "{Global Radiation Magnetohydrodynamic Simulations of sub-Eddington Accretion Disks around Supermassive Black Holes}",
      journal = {\apj},
         year = 2019,
        month = nov,
       volume = {885},
       number = {2},
          eid = {144},
        pages = {144},
          doi = {10.3847/1538-4357/ab4a00},
archivePrefix = {arXiv},
       eprint = {1904.01674},
 primaryClass = {astro-ph.HE},
       adsurl = {https://ui.adsabs.harvard.edu/abs/2019ApJ...885..144J}
}

@ARTICLE{Liska2022_truncated,
       author = {{Liska}, M.~T.~P. and {Musoke}, G. and {Tchekhovskoy}, A. and {Porth}, O. and {Beloborodov}, A.~M.},
        title = "{Formation of Magnetically Truncated Accretion Disks in 3D Radiation-transport Two-temperature GRMHD Simulations}",
      journal = {\apjl},
         year = 2022,
        month = aug,
       volume = {935},
       number = {1},
          eid = {L1},
        pages = {L1},
          doi = {10.3847/2041-8213/ac84db},
archivePrefix = {arXiv},
       eprint = {2201.03526},
 primaryClass = {astro-ph.HE},
       adsurl = {https://ui.adsabs.harvard.edu/abs/2022ApJ...935L...1L}
}

@ARTICLE{Salvesen2016_MagDom,
       author = {{Salvesen}, Greg and {Armitage}, Philip J. and {Simon}, Jacob B. and {Begelman}, Mitchell C.},
        title = "{Strongly magnetized accretion discs require poloidal flux}",
      journal = {\mnras},
         year = 2016,
        month = aug,
       volume = {460},
       number = {4},
        pages = {3488-3493},
          doi = {10.1093/mnras/stw1231},
archivePrefix = {arXiv},
       eprint = {1602.04810},
 primaryClass = {astro-ph.HE},
       adsurl = {https://ui.adsabs.harvard.edu/abs/2016MNRAS.460.3488S}
}

@ARTICLE{Jiang2014,
       author = {{Jiang}, Yan-Fei and {Stone}, James M. and {Davis}, Shane W.},
        title = "{Radiation Magnetohydrodynamic Simulations of the Formation of Hot Accretion Disk Coronae}",
      journal = {\apj},
         year = 2014,
        month = apr,
       volume = {784},
       number = {2},
          eid = {169},
        pages = {169},
          doi = {10.1088/0004-637X/784/2/169},
archivePrefix = {arXiv},
       eprint = {1402.2979},
 primaryClass = {astro-ph.HE},
       adsurl = {https://ui.adsabs.harvard.edu/abs/2014ApJ...784..169J}
}

@ARTICLE{Fabian2015,
       author = {{Fabian}, A.~C. and {Lohfink}, A. and {Kara}, E. and {Parker}, M.~L. and {Vasudevan}, R. and {Reynolds}, C.~S.},
        title = "{Properties of AGN coronae in the NuSTAR era}",
      journal = {\mnras},
         year = 2015,
        month = aug,
       volume = {451},
       number = {4},
        pages = {4375-4383},
          doi = {10.1093/mnras/stv1218},
archivePrefix = {arXiv},
       eprint = {1505.07603},
 primaryClass = {astro-ph.HE},
       adsurl = {https://ui.adsabs.harvard.edu/abs/2015MNRAS.451.4375F}
}

@ARTICLE{Scepi2024,
       author = {{Scepi}, Nicolas and {Begelman}, Mitchell C. and {Dexter}, Jason},
        title = "{Magnetic support, wind-driven accretion, coronal heating, and fast outflows in a thin magnetically arrested disc}",
      journal = {\mnras},
         year = 2024,
        month = jan,
       volume = {527},
       number = {1},
        pages = {1424-1443},
          doi = {10.1093/mnras/stad3299},
archivePrefix = {arXiv},
       eprint = {2302.10226},
 primaryClass = {astro-ph.HE},
       adsurl = {https://ui.adsabs.harvard.edu/abs/2024MNRAS.527.1424S}
}

@ARTICLE{Remillard2006,
       author = {{Remillard}, Ronald A. and {McClintock}, Jeffrey E.},
        title = "{X-Ray Properties of Black-Hole Binaries}",
      journal = {\araa},
         year = 2006,
        month = sep,
       volume = {44},
       number = {1},
        pages = {49-92},
          doi = {10.1146/annurev.astro.44.051905.092532},
archivePrefix = {arXiv},
       eprint = {astro-ph/0606352},
 primaryClass = {astro-ph},
       adsurl = {https://ui.adsabs.harvard.edu/abs/2006ARA&A..44...49R}
}

@ARTICLE{Done2007,
       author = {{Done}, Chris and {Gierli{\'n}ski}, Marek and {Kubota}, Aya},
        title = "{Modelling the behaviour of accretion flows in X-ray binaries. Everything you always wanted to know about accretion but were afraid to ask}",
      journal = {\aapr},
         year = 2007,
        month = dec,
       volume = {15},
       number = {1},
        pages = {1-66},
          doi = {10.1007/s00159-007-0006-1},
archivePrefix = {arXiv},
       eprint = {0708.0148},
 primaryClass = {astro-ph},
       adsurl = {https://ui.adsabs.harvard.edu/abs/2007A&ARv..15....1D}
}

@ARTICLE{Meyer1994,
       author = {{Meyer}, F. and {Meyer-Hofmeister}, E.},
        title = "{Accretion disk evaporation by a coronal siphon flow.}",
      journal = {\aap},
         year = 1994,
        month = aug,
       volume = {288},
        pages = {175-182},
       adsurl = {https://ui.adsabs.harvard.edu/abs/1994A&A...288..175M}
}

@ARTICLE{Cho2022,
       author = {{Cho}, Hyerin and {Narayan}, Ramesh},
        title = "{Analytical Model of Disk Evaporation and State Transitions in Accreting Black Holes}",
      journal = {\apj},
         year = 2022,
        month = jun,
       volume = {932},
       number = {2},
          eid = {97},
        pages = {97},
          doi = {10.3847/1538-4357/ac6d5c},
archivePrefix = {arXiv},
       eprint = {2204.07495},
 primaryClass = {astro-ph.HE},
       adsurl = {https://ui.adsabs.harvard.edu/abs/2022ApJ...932...97C}
}

@ARTICLE{Bambic2024,
       author = {{Bambic}, Christopher J. and {Quataert}, Eliot and {Kunz}, Matthew W.},
        title = "{Local models of two-temperature accretion disc coronae - I. Structure, outflows, and energetics}",
      journal = {\mnras},
         year = 2024,
        month = jan,
       volume = {527},
       number = {2},
        pages = {2895-2918},
          doi = {10.1093/mnras/stad3261},
archivePrefix = {arXiv},
       eprint = {2304.06067},
 primaryClass = {astro-ph.HE},
       adsurl = {https://ui.adsabs.harvard.edu/abs/2024MNRAS.527.2895B}
}

@ARTICLE{Liu2007,
       author = {{Liu}, B.~F. and {Taam}, Ronald E. and {Meyer-Hofmeister}, E. and {Meyer}, F.},
        title = "{The Existence of Inner Cool Disks in the Low/Hard State of Accreting Black Holes}",
      journal = {\apj},
         year = 2007,
        month = dec,
       volume = {671},
       number = {1},
        pages = {695-705},
          doi = {10.1086/522619},
archivePrefix = {arXiv},
       eprint = {0709.0143},
 primaryClass = {astro-ph},
       adsurl = {https://ui.adsabs.harvard.edu/abs/2007ApJ...671..695L}
}

@ARTICLE{Ferreira2006,
       author = {{Ferreira}, J. and {Petrucci}, P. -O. and {Henri}, G. and {Saug{\'e}}, L. and {Pelletier}, G.},
        title = "{A unified accretion-ejection paradigm for black hole X-ray binaries. I. The dynamical constituents}",
      journal = {\aap},
         year = 2006,
        month = mar,
       volume = {447},
       number = {3},
        pages = {813-825},
          doi = {10.1051/0004-6361:20052689},
archivePrefix = {arXiv},
       eprint = {astro-ph/0511123},
 primaryClass = {astro-ph},
       adsurl = {https://ui.adsabs.harvard.edu/abs/2006A&A...447..813F}
}

@ARTICLE{Ferreira1997,
       author = {{Ferreira}, J.},
        title = "{Magnetically-driven jets from Keplerian accretion discs.}",
      journal = {\aap},
         year = 1997,
        month = mar,
       volume = {319},
        pages = {340-359},
          doi = {10.48550/arXiv.astro-ph/9607057},
archivePrefix = {arXiv},
       eprint = {astro-ph/9607057},
 primaryClass = {astro-ph},
       adsurl = {https://ui.adsabs.harvard.edu/abs/1997A&A...319..340F}
}

@ARTICLE{Narayan1994,
       author = {{Narayan}, Ramesh and {Yi}, Insu},
        title = "{Advection-dominated Accretion: A Self-similar Solution}",
      journal = {\apjl},
         year = 1994,
        month = jun,
       volume = {428},
        pages = {L13},
          doi = {10.1086/187381},
archivePrefix = {arXiv},
       eprint = {astro-ph/9403052},
 primaryClass = {astro-ph},
       adsurl = {https://ui.adsabs.harvard.edu/abs/1994ApJ...428L..13N}
}

@ARTICLE{Narayan1995,
       author = {{Narayan}, Ramesh and {Yi}, Insu},
        title = "{Advection-dominated Accretion: Underfed Black Holes and Neutron Stars}",
      journal = {\apj},
         year = 1995,
        month = oct,
       volume = {452},
        pages = {710},
          doi = {10.1086/176343},
archivePrefix = {arXiv},
       eprint = {astro-ph/9411059},
 primaryClass = {astro-ph},
       adsurl = {https://ui.adsabs.harvard.edu/abs/1995ApJ...452..710N}
}

@ARTICLE{Haardt1991,
       author = {{Haardt}, F. and {Maraschi}, L.},
        title = "{A Two-Phase Model for the X-Ray Emission from Seyfert Galaxies}",
      journal = {\apjl},
         year = 1991,
        month = oct,
       volume = {380},
        pages = {L51},
          doi = {10.1086/186171},
       adsurl = {https://ui.adsabs.harvard.edu/abs/1991ApJ...380L..51H}
}

@ARTICLE{Liu1999,
       author = {{Liu}, B.~F. and {Yuan}, W. and {Meyer}, F. and {Meyer-Hofmeister}, E. and {Xie}, G.~Z.},
        title = "{Evaporation of Accretion Disks around Black Holes: The Disk-Corona Transition and the Connection to the Advection-dominated Accretion Flow}",
      journal = {\apjl},
         year = 1999,
        month = dec,
       volume = {527},
       number = {1},
        pages = {L17-L20},
          doi = {10.1086/312383},
archivePrefix = {arXiv},
       eprint = {astro-ph/9911051},
 primaryClass = {astro-ph},
       adsurl = {https://ui.adsabs.harvard.edu/abs/1999ApJ...527L..17L}
}

@ARTICLE{Miller2006,
       author = {{Miller}, J.~M. and {Homan}, J. and {Steeghs}, D. and {Rupen}, M. and {Hunstead}, R.~W. and {Wijnands}, R. and {Charles}, P.~A. and {Fabian}, A.~C.},
        title = "{A Long, Hard Look at the Low/Hard State in Accreting Black Holes}",
      journal = {\apj},
         year = 2006,
        month = dec,
       volume = {653},
       number = {1},
        pages = {525-535},
          doi = {10.1086/508644},
archivePrefix = {arXiv},
       eprint = {astro-ph/0602633},
 primaryClass = {astro-ph},
       adsurl = {https://ui.adsabs.harvard.edu/abs/2006ApJ...653..525M}
}

@ARTICLE{Kara2019,
       author = {{Kara}, E. and {Steiner}, J.~F. and {Fabian}, A.~C. and {Cackett}, E.~M. and {Uttley}, P. and {Remillard}, R.~A. and {Gendreau}, K.~C. and {Arzoumanian}, Z. and {Altamirano}, D. and {Eikenberry}, S. and {Enoto}, T. and {Homan}, J. and {Neilsen}, J. and {Stevens}, A.~L.},
        title = "{The corona contracts in a black-hole transient}",
      journal = {Natur},
         year = 2019,
        month = jan,
       volume = {565},
       number = {7738},
        pages = {198-201},
          doi = {10.1038/s41586-018-0803-x},
archivePrefix = {arXiv},
       eprint = {1901.03877},
 primaryClass = {astro-ph.HE},
       adsurl = {https://ui.adsabs.harvard.edu/abs/2019Natur.565..198K}
}

@ARTICLE{Huang2023,
       author = {{Huang}, Jiahui and {Jiang}, Yan-Fei and {Feng}, Hua and {Davis}, Shane W. and {Stone}, James M. and {Middleton}, Matthew J.},
        title = "{Global 3D Radiation Magnetohydrodynamic Simulations of Accretion onto a Stellar-mass Black Hole at Sub- and Near-critical Accretion Rates}",
      journal = {\apj},
         year = 2023,
        month = mar,
       volume = {945},
       number = {1},
          eid = {57},
        pages = {57},
          doi = {10.3847/1538-4357/acb6fc},
archivePrefix = {arXiv},
       eprint = {2301.12679},
 primaryClass = {astro-ph.HE},
       adsurl = {https://ui.adsabs.harvard.edu/abs/2023ApJ...945...57H}
}

@ARTICLE{Zdziarski1999,
       author = {{Zdziarski}, Andrzej A. and {Lubi{\'n}ski}, Piotr and {Smith}, David A.},
        title = "{Correlation between Compton reflection and X-ray slope in Seyferts and X-ray binaries}",
      journal = {\mnras},
         year = 1999,
        month = feb,
       volume = {303},
       number = {1},
        pages = {L11-L15},
          doi = {10.1046/j.1365-8711.1999.02343.x},
archivePrefix = {arXiv},
       eprint = {astro-ph/9812215},
 primaryClass = {astro-ph},
       adsurl = {https://ui.adsabs.harvard.edu/abs/1999MNRAS.303L..11Z}
}

@ARTICLE{Reis2010,
       author = {{Reis}, R.~C. and {Fabian}, A.~C. and {Miller}, J.~M.},
        title = "{Black hole accretion discs in the canonical low-hard state}",
      journal = {\mnras},
         year = 2010,
        month = feb,
       volume = {402},
       number = {2},
        pages = {836-854},
          doi = {10.1111/j.1365-2966.2009.15976.x},
archivePrefix = {arXiv},
       eprint = {0911.1151},
 primaryClass = {astro-ph.HE},
       adsurl = {https://ui.adsabs.harvard.edu/abs/2010MNRAS.402..836R}
}

@ARTICLE{Sunyaev1980,
       author = {{Sunyaev}, R.~A. and {Titarchuk}, L.~G.},
        title = "{Comptonization of X-Rays in Plasma Clouds - Typical Radiation Spectra}",
      journal = {\aap},
         year = 1980,
        month = jun,
       volume = {86},
        pages = {121},
       adsurl = {https://ui.adsabs.harvard.edu/abs/1980A&A....86..121S}
}

@INCOLLECTION{Belloni2010,
       author = {{Belloni}, T.~M.},
        title = "{States and Transitions in Black Hole Binaries}",
    booktitle = {Lecture Notes in Physics},
         year = 2010,
       editor = {{Belloni}, Tomaso},
    publisher = {Berlin: Springer Verlag},
       volume = {794},
        pages = {53},
       adsurl = {https://ui.adsabs.harvard.edu/abs/2010LNP...794...53B}
}

@ARTICLE{Blandford1977,
       author = {{Blandford}, R.~D. and {Znajek}, R.~L.},
        title = "{Electromagnetic extraction of energy from Kerr black holes.}",
      journal = {\mnras},
         year = 1977,
        month = may,
       volume = {179},
        pages = {433-456},
          doi = {10.1093/mnras/179.3.433},
       adsurl = {https://ui.adsabs.harvard.edu/abs/1977MNRAS.179..433B}
}

@ARTICLE{Balbus1991,
       author = {{Balbus}, Steven A. and {Hawley}, John F.},
        title = "{A Powerful Local Shear Instability in Weakly Magnetized Disks. I. Linear Analysis}",
      journal = {\apj},
         year = 1991,
        month = jul,
       volume = {376},
        pages = {214},
          doi = {10.1086/170270},
       adsurl = {https://ui.adsabs.harvard.edu/abs/1991ApJ...376..214B}
}

@ARTICLE{Liska2024,
       author = {{Liska}, M.~T.~P. and {Kaaz}, N. and {Chatterjee}, K. and {Emami}, Razieh and {Musoke}, G.},
        title = "{Magnetic Flux Plays an Important Role during a Black Hole X-Ray Binary Outburst in Radiative Two-temperature General Relativistic Magnetohydrodynamic Simulations}",
      journal = {\apj},
         year = 2024,
        month = may,
       volume = {966},
       number = {1},
          eid = {47},
        pages = {47},
          doi = {10.3847/1538-4357/ad344a},
archivePrefix = {arXiv},
       eprint = {2309.15926},
 primaryClass = {astro-ph.HE},
       adsurl = {https://ui.adsabs.harvard.edu/abs/2024ApJ...966...47L}
}

@ARTICLE{Begelman2007,
       author = {{Begelman}, M.~C. and {Pringle}, J.~E.},
        title = "{Accretion discs with strong toroidal magnetic fields}",
      journal = {\mnras},
         year = 2007,
        month = mar,
       volume = {375},
       number = {3},
        pages = {1070-1076},
          doi = {10.1111/j.1365-2966.2006.11372.x},
archivePrefix = {arXiv},
       eprint = {astro-ph/0612300},
 primaryClass = {astro-ph},
       adsurl = {https://ui.adsabs.harvard.edu/abs/2007MNRAS.375.1070B}
}

@ARTICLE{Beloborodov2017,
       author = {{Beloborodov}, Andrei M.},
        title = "{Radiative Magnetic Reconnection Near Accreting Black Holes}",
      journal = {\apj},
         year = 2017,
        month = dec,
       volume = {850},
       number = {2},
          eid = {141},
        pages = {141},
          doi = {10.3847/1538-4357/aa8f4f},
archivePrefix = {arXiv},
       eprint = {1701.02847},
 primaryClass = {astro-ph.HE},
       adsurl = {https://ui.adsabs.harvard.edu/abs/2017ApJ...850..141B}
}

@ARTICLE{Ressler2015,
       author = {{Ressler}, S.~M. and {Tchekhovskoy}, A. and {Quataert}, E. and {Chandra}, M. and {Gammie}, C.~F.},
        title = "{Electron thermodynamics in GRMHD simulations of low-luminosity black hole accretion}",
      journal = {\mnras},
         year = 2015,
        month = dec,
       volume = {454},
       number = {2},
        pages = {1848-1870},
          doi = {10.1093/mnras/stv2084},
archivePrefix = {arXiv},
       eprint = {1509.04717},
 primaryClass = {astro-ph.HE},
       adsurl = {https://ui.adsabs.harvard.edu/abs/2015MNRAS.454.1848R}
}

@ARTICLE{Jiang2013,
       author = {{Jiang}, Yan-Fei and {Stone}, James M. and {Davis}, Shane W.},
        title = "{On the Thermal Stability of Radiation-dominated Accretion Disks}",
      journal = {\apj},
         year = 2013,
        month = nov,
       volume = {778},
       number = {1},
          eid = {65},
        pages = {65},
          doi = {10.1088/0004-637X/778/1/65},
archivePrefix = {arXiv},
       eprint = {1309.5646},
 primaryClass = {astro-ph.HE},
       adsurl = {https://ui.adsabs.harvard.edu/abs/2013ApJ...778...65J}
}

@ARTICLE{Hopkins2024_sim,
       author = {{Hopkins}, Philip F. and {Squire}, Jonathan and {Su}, Kung-Yi and {Steinwandel}, Ulrich P. and {Kremer}, Kyle and {Shi}, Yanlong and {Grudic}, Michael Y. and {Wellons}, Sarah and {Faucher-Giguere}, Claude-Andre and {Angles-Alcazar}, Daniel and {Murray}, Norman and {Quataert}, Eliot},
        title = "{FORGE'd in FIRE II: The Formation of Magnetically-Dominated Quasar Accretion Disks from Cosmological Initial Conditions}",
      journal = {The Open Journal of Astrophysics},
         year = 2024,
        month = mar,
       volume = {7},
          eid = {19},
        pages = {19},
          doi = {10.21105/astro.2310.04506},
archivePrefix = {arXiv},
       eprint = {2310.04506},
 primaryClass = {astro-ph.HE},
       adsurl = {https://ui.adsabs.harvard.edu/abs/2024OJAp....7E..19H}
}

@ARTICLE{Dexter2021,
       author = {{Dexter}, Jason and {Scepi}, Nicolas and {Begelman}, Mitchell C.},
        title = "{Radiation GRMHD Simulations of the Hard State of Black Hole X-Ray Binaries and the Collapse of a Hot Accretion Flow}",
      journal = {\apjl},
         year = 2021,
        month = oct,
       volume = {919},
       number = {2},
          eid = {L20},
        pages = {L20},
          doi = {10.3847/2041-8213/ac2608},
archivePrefix = {arXiv},
       eprint = {2109.06239},
 primaryClass = {astro-ph.HE},
       adsurl = {https://ui.adsabs.harvard.edu/abs/2021ApJ...919L..20D}
}

@ARTICLE{Bambic2024_Conduction,
       author = {{Bambic}, Christopher J. and {Quataert}, Eliot and {Kunz}, Matthew W. and {Jiang}, Yan-Fei},
        title = "{Local models of two-temperature accretion disc coronae - II. Ion thermal conduction and the absence of disc evaporation}",
      journal = {\mnras},
         year = 2024,
        month = may,
       volume = {530},
       number = {2},
        pages = {1812-1828},
          doi = {10.1093/mnras/stae696},
archivePrefix = {arXiv},
       eprint = {2401.05482},
 primaryClass = {astro-ph.HE},
       adsurl = {https://ui.adsabs.harvard.edu/abs/2024MNRAS.530.1812B}
}

@ARTICLE{Sadowski2013,
       author = {{S{\k{a}}dowski}, Aleksander and {Narayan}, Ramesh and {Tchekhovskoy}, Alexander and {Zhu}, Yucong},
        title = "{Semi-implicit scheme for treating radiation under M1 closure in general relativistic conservative fluid dynamics codes}",
      journal = {\mnras},
         year = 2013,
        month = mar,
       volume = {429},
       number = {4},
        pages = {3533-3550},
          doi = {10.1093/mnras/sts632},
archivePrefix = {arXiv},
       eprint = {1212.5050},
 primaryClass = {astro-ph.HE},
       adsurl = {https://ui.adsabs.harvard.edu/abs/2013MNRAS.429.3533S}
}

@ARTICLE{Ressler2017,
       author = {{Ressler}, S.~M. and {Tchekhovskoy}, A. and {Quataert}, E. and {Gammie}, C.~F.},
        title = "{The disc-jet symbiosis emerges: modelling the emission of Sagittarius A* with electron thermodynamics}",
      journal = {\mnras},
         year = 2017,
        month = may,
       volume = {467},
       number = {3},
        pages = {3604-3619},
          doi = {10.1093/mnras/stx364},
archivePrefix = {arXiv},
       eprint = {1611.09365},
 primaryClass = {astro-ph.HE},
       adsurl = {https://ui.adsabs.harvard.edu/abs/2017MNRAS.467.3604R}
}

@ARTICLE{Tanaka1996,
       author = {{Tanaka}, Y. and {Shibazaki}, N.},
        title = "{X-ray Novae}",
      journal = {\araa},
         year = 1996,
        month = jan,
       volume = {34},
        pages = {607-644},
          doi = {10.1146/annurev.astro.34.1.607},
       adsurl = {https://ui.adsabs.harvard.edu/abs/1996ARA&A..34..607T}
}

@ARTICLE{Dunn2010,
       author = {{Dunn}, R.~J.~H. and {Fender}, R.~P. and {K{\"o}rding}, E.~G. and {Belloni}, T. and {Cabanac}, C.},
        title = "{A global spectral study of black hole X-ray binaries}",
      journal = {\mnras},
         year = 2010,
        month = mar,
       volume = {403},
       number = {1},
        pages = {61-82},
          doi = {10.1111/j.1365-2966.2010.16114.x},
archivePrefix = {arXiv},
       eprint = {0912.0142},
 primaryClass = {astro-ph.HE},
       adsurl = {https://ui.adsabs.harvard.edu/abs/2010MNRAS.403...61D}
}

@ARTICLE{Zdziarski2021,
       author = {{Zdziarski}, Andrzej A. and {Jourdain}, Elisabeth and {Lubi{\'n}ski}, Piotr and {Szanecki}, Micha{\l} and {Nied{\'z}wiecki}, Andrzej and {Veledina}, Alexandra and {Poutanen}, Juri and {Dzie{\l}ak}, Marta A. and {Roques}, Jean-Pierre},
        title = "{Hybrid Comptonization and Electron-Positron Pair Production in the Black-hole X-Ray Binary MAXI J1820+070}",
      journal = {\apjl},
         year = 2021,
        month = jun,
       volume = {914},
       number = {1},
          eid = {L5},
        pages = {L5},
          doi = {10.3847/2041-8213/ac0147},
archivePrefix = {arXiv},
       eprint = {2104.04316},
 primaryClass = {astro-ph.HE},
       adsurl = {https://ui.adsabs.harvard.edu/abs/2021ApJ...914L...5Z}
}

@INCOLLECTION{Kalemci2022,
       author = {{Kalemci}, Emrah and {Kara}, Erin and {Tomsick}, John A.},
        title = "{Black Holes: Timing and Spectral Properties and Evolution}",
    booktitle = {Handbook of X-ray and Gamma-ray Astrophysics},
         year = 2022,
       editor = {{Bambi}, Cosimo and {Sangangelo}, Andrea},
          eid = {9},
        pages = {9},
          doi = {10.1007/978-981-16-4544-0_100-1},
       adsurl = {https://ui.adsabs.harvard.edu/abs/2022hxga.book....9K}
}

@ARTICLE{Reis2013,
       author = {{Reis}, R.~C. and {Miller}, J.~M.},
        title = "{On the Size and Location of the X-Ray Emitting Coronae around Black Holes}",
      journal = {\apjl},
         year = 2013,
        month = may,
       volume = {769},
       number = {1},
          eid = {L7},
        pages = {L7},
          doi = {10.1088/2041-8205/769/1/L7},
archivePrefix = {arXiv},
       eprint = {1304.4947},
 primaryClass = {astro-ph.HE},
       adsurl = {https://ui.adsabs.harvard.edu/abs/2013ApJ...769L...7R}
}

@ARTICLE{Zdziarski2004,
       author = {{Zdziarski}, A.~A. and {Gierli{\'n}ski}, M.},
        title = "{Radiative Processes, Spectral States and Variability of Black-Hole Binaries}",
      journal = {Progress of Theoretical Physics Supplement},
         year = 2004,
        month = jan,
       volume = {155},
        pages = {99-119},
          doi = {10.1143/PTPS.155.99},
archivePrefix = {arXiv},
       eprint = {astro-ph/0403683},
 primaryClass = {astro-ph},
       adsurl = {https://ui.adsabs.harvard.edu/abs/2004PThPS.155...99Z}
}

@ARTICLE{Grove1998,
       author = {{Grove}, J.~E. and {Johnson}, W.~N. and {Kroeger}, R.~A. and {McNaron-Brown}, K. and {Skibo}, J.~G. and {Phlips}, B.~F.},
        title = "{Gamma-Ray Spectral States of Galactic Black Hole Candidates}",
      journal = {\apj},
         year = 1998,
        month = jun,
       volume = {500},
       number = {2},
        pages = {899-908},
          doi = {10.1086/305746},
archivePrefix = {arXiv},
       eprint = {astro-ph/9802242},
 primaryClass = {astro-ph},
       adsurl = {https://ui.adsabs.harvard.edu/abs/1998ApJ...500..899G}
}

@ARTICLE{Wu2008,
       author = {{Wu}, Qingwen and {Gu}, Minfeng},
        title = "{The X-Ray Spectral Evolution in X-Ray Binaries and Its Application to Constrain the Black Hole Mass of Ultraluminous X-Ray Sources}",
      journal = {\apj},
         year = 2008,
        month = jul,
       volume = {682},
       number = {1},
        pages = {212-217},
          doi = {10.1086/588187},
archivePrefix = {arXiv},
       eprint = {0803.2551},
 primaryClass = {astro-ph},
       adsurl = {https://ui.adsabs.harvard.edu/abs/2008ApJ...682..212W}
}

@ARTICLE{Motta2009,
       author = {{Motta}, S. and {Belloni}, T. and {Homan}, J.},
        title = "{The evolution of the high-energy cut-off in the X-ray spectrum of GX 339-4 across a hard-to-soft transition}",
      journal = {\mnras},
         year = 2009,
        month = dec,
       volume = {400},
       number = {3},
        pages = {1603-1612},
          doi = {10.1111/j.1365-2966.2009.15566.x},
archivePrefix = {arXiv},
       eprint = {0908.2451},
 primaryClass = {astro-ph.HE},
       adsurl = {https://ui.adsabs.harvard.edu/abs/2009MNRAS.400.1603M}
}

@ARTICLE{Fender2001,
       author = {{Fender}, R.~P.},
        title = "{Powerful jets from black hole X-ray binaries in low/hard X-ray states}",
      journal = {\mnras},
         year = 2001,
        month = mar,
       volume = {322},
       number = {1},
        pages = {31-42},
          doi = {10.1046/j.1365-8711.2001.04080.x},
archivePrefix = {arXiv},
       eprint = {astro-ph/0008447},
 primaryClass = {astro-ph},
       adsurl = {https://ui.adsabs.harvard.edu/abs/2001MNRAS.322...31F}
}

@ARTICLE{Liska2022,
       author = {{Liska}, M.~T.~P. and {Chatterjee}, K. and {Issa}, D. and {Yoon}, D. and {Kaaz}, N. and {Tchekhovskoy}, A. and {van Eijnatten}, D. and {Musoke}, G. and {Hesp}, C. and {Rohoza}, V. and et al.},
        title = "{H-AMR: A New GPU-accelerated GRMHD Code for Exascale Computing with 3D Adaptive Mesh Refinement and Local Adaptive Time Stepping}",
      journal = {\apjs},
         year = 2022,
        month = dec,
       volume = {263},
       number = {2},
          eid = {26},
        pages = {26},
          doi = {10.3847/1538-4365/ac9966},
archivePrefix = {arXiv},
       eprint = {1912.10192},
 primaryClass = {astro-ph.HE},
       adsurl = {https://ui.adsabs.harvard.edu/abs/2022ApJS..263...26L}
}

@ARTICLE{Sadowski2017,
       author = {{S{\k{a}}dowski}, Aleksander and {Wielgus}, Maciek and {Narayan}, Ramesh and {Abarca}, David and {McKinney}, Jonathan C. and {Chael}, Andrew},
        title = "{Radiative, two-temperature simulations of low-luminosity black hole accretion flows in general relativity}",
      journal = {\mnras},
         year = 2017,
        month = apr,
       volume = {466},
       number = {1},
        pages = {705-725},
          doi = {10.1093/mnras/stw3116},
archivePrefix = {arXiv},
       eprint = {1605.03184},
 primaryClass = {astro-ph.HE},
       adsurl = {https://ui.adsabs.harvard.edu/abs/2017MNRAS.466..705S}
}

@ARTICLE{Gammie2003,
       author = {{Gammie}, Charles F. and {McKinney}, Jonathan C. and {T{\'o}th}, G{\'a}bor},
        title = "{HARM: A Numerical Scheme for General Relativistic Magnetohydrodynamics}",
      journal = {\apj},
         year = 2003,
        month = may,
       volume = {589},
       number = {1},
        pages = {444-457},
          doi = {10.1086/374594},
archivePrefix = {arXiv},
       eprint = {astro-ph/0301509},
 primaryClass = {astro-ph},
       adsurl = {https://ui.adsabs.harvard.edu/abs/2003ApJ...589..444G}
}

@ARTICLE{Kerr1963,
       author = {{Kerr}, Roy P.},
        title = "{Gravitational Field of a Spinning Mass as an Example of Algebraically Special Metrics}",
      journal = {\prl},
         year = 1963,
        month = sep,
       volume = {11},
       number = {5},
        pages = {237-238},
          doi = {10.1103/PhysRevLett.11.237},
       adsurl = {https://ui.adsabs.harvard.edu/abs/1963PhRvL..11..237K}
}

@ARTICLE{Gammie2004,
       author = {{Gammie}, Charles F. and {Shapiro}, Stuart L. and {McKinney}, Jonathan C.},
        title = "{Black Hole Spin Evolution}",
      journal = {\apj},
         year = 2004,
        month = feb,
       volume = {602},
       number = {1},
        pages = {312-319},
          doi = {10.1086/380996},
archivePrefix = {arXiv},
       eprint = {astro-ph/0310886},
 primaryClass = {astro-ph},
       adsurl = {https://ui.adsabs.harvard.edu/abs/2004ApJ...602..312G}
}

@ARTICLE{Fishbone1976,
       author = {{Fishbone}, L.~G. and {Moncrief}, V.},
        title = "{Relativistic fluid disks in orbit around Kerr black holes.}",
      journal = {\apj},
         year = 1976,
        month = aug,
       volume = {207},
        pages = {962-976},
          doi = {10.1086/154565},
       adsurl = {https://ui.adsabs.harvard.edu/abs/1976ApJ...207..962F}
}

@ARTICLE{Sadowski2015,
       author = {{S{\k{a}}dowski}, Aleksander and {Narayan}, Ramesh},
        title = "{Photon-conserving Comptonization in simulations of accretion discs around black holes}",
      journal = {\mnras},
         year = 2015,
        month = dec,
       volume = {454},
       number = {3},
        pages = {2372-2380},
          doi = {10.1093/mnras/stv2022},
archivePrefix = {arXiv},
       eprint = {1508.04980},
 primaryClass = {astro-ph.HE},
       adsurl = {https://ui.adsabs.harvard.edu/abs/2015MNRAS.454.2372S}
}

@ARTICLE{Hawley2011,
       author = {{Hawley}, John F. and {Guan}, Xiaoyue and {Krolik}, Julian H.},
        title = "{Assessing Quantitative Results in Accretion Simulations: From Local to Global}",
      journal = {\apj},
         year = 2011,
        month = sep,
       volume = {738},
       number = {1},
          eid = {84},
        pages = {84},
          doi = {10.1088/0004-637X/738/1/84},
archivePrefix = {arXiv},
       eprint = {1103.5987},
 primaryClass = {astro-ph.HE},
       adsurl = {https://ui.adsabs.harvard.edu/abs/2011ApJ...738...84H}
}

@ARTICLE{Tchekhovskoy2011,
       author = {{Tchekhovskoy}, Alexander and {Narayan}, Ramesh and {McKinney}, Jonathan C.},
        title = "{Efficient generation of jets from magnetically arrested accretion on a rapidly spinning black hole}",
      journal = {\mnras},
         year = 2011,
        month = nov,
       volume = {418},
       number = {1},
        pages = {L79-L83},
          doi = {10.1111/j.1745-3933.2011.01147.x},
archivePrefix = {arXiv},
       eprint = {1108.0412},
 primaryClass = {astro-ph.HE},
       adsurl = {https://ui.adsabs.harvard.edu/abs/2011MNRAS.418L..79T}
}

@ARTICLE{Begelman2022,
       author = {{Begelman}, Mitchell C. and {Scepi}, Nicolas and {Dexter}, Jason},
        title = "{What really makes an accretion disc MAD}",
      journal = {\mnras},
         year = 2022,
        month = apr,
       volume = {511},
       number = {2},
        pages = {2040-2051},
          doi = {10.1093/mnras/stab3790},
archivePrefix = {arXiv},
       eprint = {2111.02439},
 primaryClass = {astro-ph.HE},
       adsurl = {https://ui.adsabs.harvard.edu/abs/2022MNRAS.511.2040B}
}

@ARTICLE{Dhang2025,
       author = {{Dhang}, Prasun and {Dexter}, Jason and {Begelman}, Mitchell C.},
        title = "{Energy Extraction from a Black Hole by a Strongly Magnetized Thin Accretion Disk}",
      journal = {\apj},
         year = 2025,
        month = feb,
       volume = {980},
       number = {2},
          eid = {203},
        pages = {203},
          doi = {10.3847/1538-4357/ada76e},
archivePrefix = {arXiv},
       eprint = {2411.02515},
 primaryClass = {astro-ph.HE},
       adsurl = {https://ui.adsabs.harvard.edu/abs/2025ApJ...980..203D}
}

@ARTICLE{Page1974,
       author = {{Page}, Don N. and {Thorne}, Kip S.},
        title = "{Disk-Accretion onto a Black Hole. Time-Averaged Structure of Accretion Disk}",
      journal = {\apj},
         year = 1974,
        month = jul,
       volume = {191},
        pages = {499-506},
          doi = {10.1086/152990},
       adsurl = {https://ui.adsabs.harvard.edu/abs/1974ApJ...191..499P}
}

@ARTICLE{Morales2018,
       author = {{Morales Teixeira}, Danilo and {Avara}, Mark J. and {McKinney}, Jonathan C.},
        title = "{General relativistic radiation magnetohydrodynamic simulations of thin magnetically arrested discs}",
      journal = {\mnras},
         year = 2018,
        month = nov,
       volume = {480},
       number = {3},
        pages = {3547-3561},
          doi = {10.1093/mnras/sty2044},
archivePrefix = {arXiv},
       eprint = {1706.08982},
 primaryClass = {astro-ph.HE},
       adsurl = {https://ui.adsabs.harvard.edu/abs/2018MNRAS.480.3547M}
}

@ARTICLE{Chael2019,
       author = {{Chael}, Andrew and {Narayan}, Ramesh and {Johnson}, Michael D.},
        title = "{Two-temperature, Magnetically Arrested Disc simulations of the jet from the supermassive black hole in M87}",
      journal = {\mnras},
         year = 2019,
        month = jun,
       volume = {486},
       number = {2},
        pages = {2873-2895},
          doi = {10.1093/mnras/stz988},
archivePrefix = {arXiv},
       eprint = {1810.01983},
 primaryClass = {astro-ph.HE},
       adsurl = {https://ui.adsabs.harvard.edu/abs/2019MNRAS.486.2873C}
}

@ARTICLE{Tomsick2008,
       author = {{Tomsick}, John A. and {Kalemci}, Emrah and {Kaaret}, Philip and {Markoff}, Sera and {Corbel}, Stephane and {Migliari}, Simone and {Fender}, Rob and {Bailyn}, Charles D. and {Buxton}, Michelle M.},
        title = "{Broadband X-Ray Spectra of GX 339-4 and the Geometry of Accreting Black Holes in the Hard State}",
      journal = {\apj},
         year = 2008,
        month = jun,
       volume = {680},
       number = {1},
        pages = {593-601},
          doi = {10.1086/587797},
archivePrefix = {arXiv},
       eprint = {0802.3357},
 primaryClass = {astro-ph},
       adsurl = {https://ui.adsabs.harvard.edu/abs/2008ApJ...680..593T}
}

@ARTICLE{Dhawan2000,
       author = {{Dhawan}, V. and {Mirabel}, I.~F. and {Rodr{\'\i}guez}, L.~F.},
        title = "{AU-Scale Synchrotron Jets and Superluminal Ejecta in GRS 1915+105}",
      journal = {\apj},
         year = 2000,
        month = nov,
       volume = {543},
       number = {1},
        pages = {373-385},
          doi = {10.1086/317088},
archivePrefix = {arXiv},
       eprint = {astro-ph/0006086},
 primaryClass = {astro-ph},
       adsurl = {https://ui.adsabs.harvard.edu/abs/2000ApJ...543..373D}
}

@ARTICLE{Stirling2001,
       author = {{Stirling}, A.~M. and {Spencer}, R.~E. and {de la Force}, C.~J. and {Garrett}, M.~A. and {Fender}, R.~P. and {Ogley}, R.~N.},
        title = "{A relativistic jet from Cygnus X-1 in the low/hard X-ray state}",
      journal = {\mnras},
         year = 2001,
        month = nov,
       volume = {327},
       number = {4},
        pages = {1273-1278},
          doi = {10.1046/j.1365-8711.2001.04821.x},
archivePrefix = {arXiv},
       eprint = {astro-ph/0107192},
 primaryClass = {astro-ph},
       adsurl = {https://ui.adsabs.harvard.edu/abs/2001MNRAS.327.1273S}
}

@ARTICLE{Garcia2015,
       author = {{Garc{\'\i}a}, Javier A. and {Steiner}, James F. and {McClintock}, Jeffrey E. and {Remillard}, Ronald A. and {Grinberg}, Victoria and {Dauser}, Thomas},
        title = "{X-Ray Reflection Spectroscopy of the Black Hole GX 339--4: Exploring the Hard State with Unprecedented Sensitivity}",
      journal = {\apj},
         year = 2015,
        month = nov,
       volume = {813},
       number = {2},
          eid = {84},
        pages = {84},
          doi = {10.1088/0004-637X/813/2/84},
archivePrefix = {arXiv},
       eprint = {1505.03607},
 primaryClass = {astro-ph.HE},
       adsurl = {https://ui.adsabs.harvard.edu/abs/2015ApJ...813...84G}
}

@ARTICLE{Furst2015,
       author = {{F{\"u}rst}, F. and {Nowak}, M.~A. and {Tomsick}, J.~A. and {Miller}, J.~M. and {Corbel}, S. and {Bachetti}, M. and {Boggs}, S.~E. and {Christensen}, F.~E. and {Craig}, W.~W. and {Fabian}, A.~C. and et al.},
        title = "{The Complex Accretion Geometry of GX 339-4 as Seen by NuSTAR and Swift}",
      journal = {\apj},
         year = 2015,
        month = aug,
       volume = {808},
       number = {2},
          eid = {122},
        pages = {122},
          doi = {10.1088/0004-637X/808/2/122},
archivePrefix = {arXiv},
       eprint = {1506.01381},
 primaryClass = {astro-ph.HE},
       adsurl = {https://ui.adsabs.harvard.edu/abs/2015ApJ...808..122F}
}

@ARTICLE{WangJi2018,
       author = {{Wang-Ji}, Jingyi and {Garc{\'\i}a}, Javier A. and {Steiner}, James F. and
         {Tomsick}, John A. and {Harrison}, Fiona A. and {Bambi}, Cosimo and
         {Petrucci}, Pierre-Olivier and {Ferreira}, Jonathan and
         {Chakravorty}, Susmita and {Clavel}, Ma{\"\i}ca},
        title = "{The Evolution of GX 339-4 in the Low-hard State as Seen by NuSTAR and Swift}",
      journal = {\apj},
         year = 2018,
        month = mar,
       volume = {855},
       number = {1},
        pages = {61},
archivePrefix = {arXiv},
       eprint = {1712.02571},
 primaryClass = {astro-ph.HE},
       adsurl = {https://ui.adsabs.harvard.edu/abs/2018ApJ...855...61W},
}

@ARTICLE{Zhang2026,
       author = {{Zhang}, Jonathan and {Thompson}, Christopher},
        title = "{Pair-Rich Corona of an Accreting Kerr Black Hole}",
      journal = {arXiv e-prints},
         year = 2026,
        month = apr,
          eid = {arXiv:2604.24961},
        pages = {arXiv:2604.24961},
          doi = {10.48550/arXiv.2604.24961},
archivePrefix = {arXiv},
       eprint = {2604.24961},
 primaryClass = {astro-ph.HE},
       adsurl = {https://ui.adsabs.harvard.edu/abs/2026arXiv260424961Z}
}

@ARTICLE{Groselj2024,
       author = {{Gro{\v{s}}elj}, Daniel and {Hakobyan}, Hayk and {Beloborodov}, Andrei M. and {Sironi}, Lorenzo and {Philippov}, Alexander},
        title = "{Radiative Particle-in-Cell Simulations of Turbulent Comptonization in Magnetized Black-Hole Coronae}",
      journal = {\prl},
         year = 2024,
        month = feb,
       volume = {132},
       number = {8},
          eid = {085202},
        pages = {085202},
          doi = {10.1103/PhysRevLett.132.085202},
archivePrefix = {arXiv},
       eprint = {2301.11327},
 primaryClass = {astro-ph.HE},
       adsurl = {https://ui.adsabs.harvard.edu/abs/2024PhRvL.132h5202G}
}

@ARTICLE{Sironi2020,
       author = {{Sironi}, Lorenzo and {Beloborodov}, Andrei M.},
        title = "{Kinetic Simulations of Radiative Magnetic Reconnection in the Coronae of Accreting Black Holes}",
      journal = {\apj},
         year = 2020,
        month = aug,
       volume = {899},
       number = {1},
          eid = {52},
        pages = {52},
          doi = {10.3847/1538-4357/aba622},
archivePrefix = {arXiv},
       eprint = {1908.08138},
 primaryClass = {astro-ph.HE},
       adsurl = {https://ui.adsabs.harvard.edu/abs/2020ApJ...899...52S}
}

@ARTICLE{Sridhar2021,
       author = {{Sridhar}, Navin and {Sironi}, Lorenzo and {Beloborodov}, Andrei M.},
        title = "{Comptonization by reconnection plasmoids in black hole coronae I: Magnetically dominated pair plasma}",
      journal = {\mnras},
         year = 2021,
        month = nov,
       volume = {507},
       number = {4},
        pages = {5625-5640},
          doi = {10.1093/mnras/stab2534},
archivePrefix = {arXiv},
       eprint = {2107.00263},
 primaryClass = {astro-ph.HE},
       adsurl = {https://ui.adsabs.harvard.edu/abs/2021MNRAS.507.5625S}
}

@ARTICLE{Nattila2024,
       author = {{N{\"a}ttil{\"a}}, Joonas},
        title = "{Radiative plasma simulations of black hole accretion flow coronae in the hard and soft states}",
      journal = {Nature Communications},
         year = 2024,
        month = dec,
       volume = {15},
       number = {1},
          eid = {7026},
        pages = {7026},
          doi = {10.1038/s41467-024-51257-1},
archivePrefix = {arXiv},
       eprint = {2408.08161},
 primaryClass = {astro-ph.HE},
       adsurl = {https://ui.adsabs.harvard.edu/abs/2024NatCo..15.7026N}
}

@ARTICLE{Nattila2022,
       author = {{N{\"a}ttil{\"a}}, Joonas and {Beloborodov}, Andrei M.},
        title = "{Heating of Magnetically Dominated Plasma by Alfv{\'e}n-Wave Turbulence}",
      journal = {\prl},
         year = 2022,
        month = feb,
       volume = {128},
       number = {7},
          eid = {075101},
        pages = {075101},
          doi = {10.1103/PhysRevLett.128.075101},
archivePrefix = {arXiv},
       eprint = {2111.15578},
 primaryClass = {astro-ph.HE},
       adsurl = {https://ui.adsabs.harvard.edu/abs/2022PhRvL.128g5101N}
}

@ARTICLE{Sridhar2023,
       author = {{Sridhar}, Navin and {Sironi}, Lorenzo and {Beloborodov}, Andrei M.},
        title = "{Comptonization by reconnection plasmoids in black hole coronae II: Electron-ion plasma}",
      journal = {\mnras},
         year = 2023,
        month = jan,
       volume = {518},
       number = {1},
        pages = {1301-1315},
          doi = {10.1093/mnras/stac2730},
archivePrefix = {arXiv},
       eprint = {2203.02856},
 primaryClass = {astro-ph.HE},
       adsurl = {https://ui.adsabs.harvard.edu/abs/2023MNRAS.518.1301S}
}

@INCOLLECTION{Fender2006,
       author = {{Fender}, Rob},
        title = "{Jets from X-ray binaries}",
    booktitle = {Compact stellar X-ray sources},
         year = 2006,
       editor = {{Lewin}, Walter H.~G. and {van der Klis}, Michiel},
       volume = {39},
        pages = {381-419},
          doi = {10.48550/arXiv.astro-ph/0303339},
       adsurl = {https://ui.adsabs.harvard.edu/abs/2006csxs.book..381F}
}

@ARTICLE{Kaaz2025,
       author = {{Kaaz}, Nicholas and {Liska}, Matthew and {Tchekhovskoy}, Alexander and {Hopkins}, Philip F. and {Jacquemin-Ide}, Jonatan},
        title = "{H-AMR FORGE'd in FIRE. I. Magnetic State Transitions, Jet Launching, and Radiative Emission in Super-Eddington, Highly Magnetized Quasar Disks Formed from Cosmological Initial Conditions}",
      journal = {\apj},
         year = 2025,
        month = feb,
       volume = {979},
       number = {2},
          eid = {248},
        pages = {248},
          doi = {10.3847/1538-4357/ad9a86},
archivePrefix = {arXiv},
       eprint = {2410.01877},
 primaryClass = {astro-ph.HE},
       adsurl = {https://ui.adsabs.harvard.edu/abs/2025ApJ...979..248K}
}

@ARTICLE{Pariev2003,
       author = {{Pariev}, V.~I. and {Blackman}, E.~G. and {Boldyrev}, S.~A.},
        title = "{Extending the Shakura-Sunyaev approach to a strongly magnetized accretion disc model}",
      journal = {\aap},
         year = 2003,
        month = aug,
       volume = {407},
        pages = {403-421},
          doi = {10.1051/0004-6361:20030868},
archivePrefix = {arXiv},
       eprint = {astro-ph/0208400},
 primaryClass = {astro-ph},
       adsurl = {https://ui.adsabs.harvard.edu/abs/2003A&A...407..403P}
}

@ARTICLE{Piran1978,
       author = {{Piran}, T.},
        title = "{The role of viscosity and cooling mechanisms in the stability of accretion disks.}",
      journal = {\apj},
         year = 1978,
        month = apr,
       volume = {221},
        pages = {652-660},
          doi = {10.1086/156069},
       adsurl = {https://ui.adsabs.harvard.edu/abs/1978ApJ...221..652P}
}

@ARTICLE{Lightman1974_time_dependence,
       author = {{Lightman}, A.~P.},
        title = "{Time-dependent accretion disks around compact objects. I. Theory and basic equations.}",
      journal = {\apj},
         year = 1974,
        month = dec,
       volume = {194},
        pages = {419-427},
          doi = {10.1086/153259},
       adsurl = {https://ui.adsabs.harvard.edu/abs/1974ApJ...194..419L}
}

@ARTICLE{Avara2016,
       author = {{Avara}, Mark J. and {McKinney}, Jonathan C. and {Reynolds}, Christopher S.},
        title = "{Efficiency of thin magnetically arrested discs around black holes}",
      journal = {\mnras},
         year = 2016,
        month = oct,
       volume = {462},
       number = {1},
        pages = {636-648},
          doi = {10.1093/mnras/stw1643},
archivePrefix = {arXiv},
       eprint = {1508.05323},
 primaryClass = {astro-ph.HE},
       adsurl = {https://ui.adsabs.harvard.edu/abs/2016MNRAS.462..636A}
}

@ARTICLE{Groselj2026,
       author = {{Gro{\v{s}}elj}, Daniel and {Philippov}, Alexander and {Beloborodov}, Andrei M. and {Mushotzky}, Richard},
        title = "{High-energy Emission from Turbulent Electron─Ion Coronae of Accreting Black Holes}",
      journal = {\apj},
         year = 2026,
        month = apr,
       volume = {1001},
       number = {1},
          eid = {64},
        pages = {64},
          doi = {10.3847/1538-4357/ae50fc},
archivePrefix = {arXiv},
       eprint = {2601.00518},
 primaryClass = {astro-ph.HE},
       adsurl = {https://ui.adsabs.harvard.edu/abs/2026ApJ..1001...64G}
}

@ARTICLE{Zhang2025,
       author = {{Zhang}, Lizhong and {Stone}, James M. and {Mullen}, Patrick D. and {Davis}, Shane W. and {Jiang}, Yan-Fei and {White}, Christopher J.},
        title = "{Radiation GRMHD Models of Accretion onto Stellar-mass Black Holes. I. Survey of Eddington Ratios}",
      journal = {\apj},
         year = 2025,
        month = dec,
       volume = {995},
       number = {1},
          eid = {26},
        pages = {26},
          doi = {10.3847/1538-4357/ae0f91},
archivePrefix = {arXiv},
       eprint = {2506.02289},
 primaryClass = {astro-ph.HE},
       adsurl = {https://ui.adsabs.harvard.edu/abs/2025ApJ...995...26Z}
}

@ARTICLE{Chatterjee2019,
       author = {{Chatterjee}, K. and {Liska}, M. and {Tchekhovskoy}, A. and {Markoff}, S.~B.},
        title = "{Accelerating AGN jets to parsec scales using general relativistic MHD simulations}",
      journal = {\mnras},
         year = 2019,
        month = dec,
       volume = {490},
       number = {2},
        pages = {2200-2218},
          doi = {10.1093/mnras/stz2626},
archivePrefix = {arXiv},
       eprint = {1904.03243},
 primaryClass = {astro-ph.HE},
       adsurl = {https://ui.adsabs.harvard.edu/abs/2019MNRAS.490.2200C}
}

@ARTICLE{Groger2025,
       author = {{Groger}, William and {Hakobyan}, Hayk and {Sironi}, Lorenzo},
        title = "{Kinetic Simulations of the Kruskal─Schwarzschild Instability in Accelerating Striped Outflows: Dynamics and Energy Dissipation}",
      journal = {\apj},
         year = 2025,
        month = may,
       volume = {984},
       number = {1},
          eid = {28},
        pages = {28},
          doi = {10.3847/1538-4357/adc446},
archivePrefix = {arXiv},
       eprint = {2412.09541},
 primaryClass = {astro-ph.HE},
       adsurl = {https://ui.adsabs.harvard.edu/abs/2025ApJ...984...28G}
}

@ARTICLE{Lowell2025,
       author = {{Lowell}, Beverly and {Jacquemin-Ide}, Jonatan and {Liska}, Matthew and {Tchekhovskoy}, Alexander},
        title = "{Evidence for low universal equilibrium black hole spin in luminous magnetically arrested disks}",
      journal = {\prd},
         year = 2025,
        month = dec,
       volume = {112},
       number = {12},
          eid = {123023},
        pages = {123023},
          doi = {10.1103/q956-3wr5},
archivePrefix = {arXiv},
       eprint = {2502.17559},
 primaryClass = {astro-ph.HE},
       adsurl = {https://ui.adsabs.harvard.edu/abs/2025PhRvD.112l3023L}
}

@ARTICLE{Curd2023,
       author = {{Curd}, Brandon and {Narayan}, Ramesh},
        title = "{GRRMHD simulations of MAD accretion discs declining from super-Eddington to sub-Eddington accretion rates}",
      journal = {\mnras},
         year = 2023,
        month = jan,
       volume = {518},
       number = {3},
        pages = {3441-3461},
          doi = {10.1093/mnras/stac3330},
archivePrefix = {arXiv},
       eprint = {2209.12081},
 primaryClass = {astro-ph.HE},
       adsurl = {https://ui.adsabs.harvard.edu/abs/2023MNRAS.518.3441C}
}

@ARTICLE{Marcel2018_Transitions,
       author = {{Marcel}, G. and {Ferreira}, J. and {Petrucci}, P.-O. and {Belmont}, R. and {Malzac}, J. and {Clavel}, M. and {Henri}, G. and {Coriat}, M. and {Corbel}, S. and {Rodriguez}, J. and {Loh}, A. and {Chakravorty}, S.},
        title = "{A unified accretion-ejection paradigm for black hole X-ray binaries. III. Spectral signatures of hybrid disk configurations}",
      journal = {\aap},
         year = 2018,
        month = sep,
       volume = {617},
          eid = {A46},
        pages = {A46},
          doi = {10.1051/0004-6361/201833124},
archivePrefix = {arXiv},
       eprint = {1805.12407},
 primaryClass = {astro-ph.HE},
       adsurl = {https://ui.adsabs.harvard.edu/abs/2018A&A...617A..46M}
}

@ARTICLE{Marcel2018_JED,
       author = {{Marcel}, G. and {Ferreira}, J. and {Petrucci}, P.-O. and {Henri}, G. and {Belmont}, R. and {Clavel}, M. and {Malzac}, J. and {Coriat}, M. and {Corbel}, S. and {Rodriguez}, J. and {Loh}, A. and {Chakravorty}, S. and {Drappeau}, S.},
        title = "{A unified accretion-ejection paradigm for black hole X-ray binaries. II. Observational signatures of jet-emitting disks}",
      journal = {\aap},
         year = 2018,
        month = jul,
       volume = {615},
          eid = {A57},
        pages = {A57},
          doi = {10.1051/0004-6361/201732069},
archivePrefix = {arXiv},
       eprint = {1803.04335},
 primaryClass = {astro-ph.HE},
       adsurl = {https://ui.adsabs.harvard.edu/abs/2018A&A...615A..57M}
}

@ARTICLE{Ripperda2022,
       author = {{Ripperda}, B. and {Liska}, M. and {Chatterjee}, K. and {Musoke}, G. and {Philippov}, A.~A. and {Markoff}, S.~B. and {Tchekhovskoy}, A. and {Younsi}, Z.},
        title = "{Black Hole Flares: Ejection of Accreted Magnetic Flux through 3D Plasmoid-mediated Reconnection}",
      journal = {\apjl},
         year = 2022,
        month = jan,
       volume = {924},
       number = {2},
          eid = {L32},
        pages = {L32},
          doi = {10.3847/2041-8213/ac46a1},
archivePrefix = {arXiv},
       eprint = {2109.15115},
 primaryClass = {astro-ph.HE},
       adsurl = {https://ui.adsabs.harvard.edu/abs/2022ApJ...924L..32R}
}

@ARTICLE{Marcel2026,
       author = {{Marcel}, Gr{\'e}goire and {Tetarenko}, Bailey and {Ingram}, Adam and {Maccarone}, Tom and {Veledina}, Alexandra and {Charles}, Phil},
        title = "{Accreting Stellar-Mass Black Holes}",
      journal = {\ssr},
         year = 2026,
        month = oct,
       volume = {222},
       number = {8},
          eid = {80},
        pages = {80},
          doi = {10.1007/s11214-026-01331-5},
archivePrefix = {arXiv},
       eprint = {2606.19952},
 primaryClass = {astro-ph.HE},
       adsurl = {https://ui.adsabs.harvard.edu/abs/2026SSRv..222...80M}
}

@ARTICLE{Reynolds2021,
       author = {{Reynolds}, Christopher S.},
        title = "{Observational Constraints on Black Hole Spin}",
      journal = {\araa},
         year = 2021,
        month = sep,
       volume = {59},
        pages = {117-154},
          doi = {10.1146/annurev-astro-112420-035022},
archivePrefix = {arXiv},
       eprint = {2011.08948},
 primaryClass = {astro-ph.HE},
       adsurl = {https://ui.adsabs.harvard.edu/abs/2021ARA&A..59..117R}
}

@ARTICLE{Zdziarski2026,
       author = {{Zdziarski}, Andrzej A. and {Marcel}, Gr{\'e}goire and {Veledina}, Alexandra and {Olejak}, Aleksandra and {Lan{\v{c}}ov{\'a}}, Debora},
        title = "{Spins of black holes in X-ray binaries and the tension with the gravitational wave measurements}",
      journal = {\nar},
         year = 2026,
        month = jun,
       volume = {102},
          eid = {101746},
        pages = {101746},
          doi = {10.1016/j.newar.2025.101746},
archivePrefix = {arXiv},
       eprint = {2506.00623},
 primaryClass = {astro-ph.HE},
       adsurl = {https://ui.adsabs.harvard.edu/abs/2026NewAR.10201746Z}
}

@ARTICLE{Liska2026,
       author = {{Liska}, M.~T.~P. and {Crozier}, C.},
        title = "{CRUX: A topology-aware load balancer for mesh-based fluid dynamics codes on GPU clusters}",
      journal = {arXiv e-prints},
         year = 2026,
        month = aug,
          eid = {arXiv:2608.30080},
        pages = {arXiv:2608.30080},
          doi = {10.48550/arXiv.2608.30080},
archivePrefix = {arXiv},
       eprint = {2608.30080},
 primaryClass = {astro-ph.IM},
       adsurl = {https://scixplorer.org/abs/2026arXiv260830080L}
}

@ARTICLE{McKinney2012,
       author = {{McKinney}, Jonathan C. and {Tchekhovskoy}, Alexander and {Blandford}, Roger D.},
        title = "{General relativistic magnetohydrodynamic simulations of magnetically choked accretion flows around black holes}",
      journal = {\mnras},
         year = 2012,
        month = jul,
       volume = {423},
       number = {4},
        pages = {3083-3117},
          doi = {10.1111/j.1365-2966.2012.21074.x},
archivePrefix = {arXiv},
       eprint = {1201.4163},
 primaryClass = {astro-ph.HE},
       adsurl = {https://scixplorer.org/abs/2012MNRAS.423.3083M}
}

@ARTICLE{Levermore1984,
       author = {{Levermore}, C.~D.},
        title = "{Relating Eddington factors to flux limiters.}",
      journal = {\jqsrt},
         year = 1984,
        month = feb,
       volume = {31},
       number = {2},
        pages = {149-160},
          doi = {10.1016/0022-4073(84)90112-2},
       adsurl = {https://scixplorer.org/abs/1984JQSRT..31..149L}
}

@ARTICLE{Squire2025,
       author = {{Squire}, Jonathan and {Quataert}, Eliot and {Hopkins}, Philip F.},
        title = "{Rapid, strongly magnetized accretion in the zero-net-vertical-flux shearing box}",
      journal = {The Open Journal of Astrophysics},
         year = 2025,
        month = apr,
       volume = {8},
          eid = {39},
        pages = {39},
          doi = {10.33232/001c.136467},
archivePrefix = {arXiv},
       eprint = {2409.05467},
 primaryClass = {astro-ph.HE},
       adsurl = {https://scixplorer.org/abs/2025OJAp....8E..39S}
}

@ARTICLE{Noble2009,
       author = {{Noble}, Scott C. and {Krolik}, Julian H. and {Hawley}, John F.},
        title = "{Direct Calculation of the Radiative Efficiency of an Accretion Disk Around a Black Hole}",
      journal = {\apj},
         year = 2009,
        month = feb,
       volume = {692},
       number = {1},
        pages = {411-421},
          doi = {10.1088/0004-637X/692/1/411},
archivePrefix = {arXiv},
       eprint = {0808.3140},
 primaryClass = {astro-ph},
       adsurl = {https://scixplorer.org/abs/2009ApJ...692..411N}
}

@ARTICLE{EHT_MAD2019,
       author = {{Event Horizon Telescope Collaboration} and {Akiyama}, Kazunori and {Alberdi}, Antxon and {Alef}, Walter and {Asada}, Keiichi and {Azulay}, Rebecca and {Baczko}, Anne-Kathrin and {Ball}, David and {Balokovi{\'c}}, Mislav and {Barrett}, John and et al.},
        title = "{First M87 Event Horizon Telescope Results. V. Physical Origin of the Asymmetric Ring}",
      journal = {\apjl},
         year = 2019,
        month = apr,
       volume = {875},
       number = {1},
          eid = {L5},
        pages = {L5},
          doi = {10.3847/2041-8213/ab0f43},
archivePrefix = {arXiv},
       eprint = {1906.11242},
 primaryClass = {astro-ph.GA},
       adsurl = {https://scixplorer.org/abs/2019ApJ...875L...5E}
}

@ARTICLE{Liska2018,
       author = {{Liska}, M. and {Hesp}, C. and {Tchekhovskoy}, A. and {Ingram}, A. and {van der Klis}, M. and {Markoff}, S.},
        title = "{Formation of precessing jets by tilted black hole discs in 3D general relativistic MHD simulations}",
      journal = {\mnras},
         year = 2018,
        month = feb,
       volume = {474},
       number = {1},
        pages = {L81-L85},
          doi = {10.1093/mnrasl/slx174},
archivePrefix = {arXiv},
       eprint = {1707.06619},
 primaryClass = {astro-ph.HE},
       adsurl = {https://scixplorer.org/abs/2018MNRAS.474L..81L}
}

@ARTICLE{Rowan2017,
       author = {{Rowan}, Michael E. and {Sironi}, Lorenzo and {Narayan}, Ramesh},
        title = "{Electron and Proton Heating in Transrelativistic Magnetic Reconnection}",
      journal = {\apj},
         year = 2017,
        month = nov,
       volume = {850},
       number = {1},
          eid = {29},
        pages = {29},
          doi = {10.3847/1538-4357/aa9380},
archivePrefix = {arXiv},
       eprint = {1708.04627},
 primaryClass = {astro-ph.HE},
       adsurl = {https://scixplorer.org/abs/2017ApJ...850...29R}
}

@book{Lie2019,
  author    = {Lie, Knut-Andreas},
  title     = {An Introduction to Reservoir Simulation Using {MATLAB/GNU Octave}: User Guide for the {MATLAB} Reservoir Simulation Toolbox ({MRST})},
  publisher = {Cambridge University Press},
  address   = {Cambridge},
  year      = {2019},
  doi       = {10.1017/9781108591416}
}

@ARTICLE{Zhang2026_SuperEddington,
       author = {{Zhang}, Lizhong and {Stone}, James M. and {White}, Christopher J. and {Davis}, Shane W. and {Jiang}, Yan-Fei and {Mullen}, Patrick D.},
        title = "{Radiation GRMHD Models of Accretion onto Stellar-mass Black Holes. II. Super-Eddington Accretion}",
      journal = {\apj},
         year = 2026,
        month = apr,
       volume = {1001},
       number = {2},
          eid = {138},
        pages = {138},
          doi = {10.3847/1538-4357/ae5521},
archivePrefix = {arXiv},
       eprint = {2509.10638},
 primaryClass = {astro-ph.HE},
       adsurl = {https://scixplorer.org/abs/2026ApJ..1001..138Z}
}

@ARTICLE{Stepney1983,
       author = {{Stepney}, S. and {Guilbert}, P.~W.},
        title = "{Numerical fits to important rates in high temperature astrophysical plasmas.}",
      journal = {\mnras},
         year = 1983,
        month = sep,
       volume = {204},
        pages = {1269-1277},
          doi = {10.1093/mnras/204.4.1269},
       adsurl = {https://scixplorer.org/abs/1983MNRAS.204.1269S}
}

@article{numpy,
  author  = {Harris, Charles R. and Millman, K. Jarrod and van der Walt, St{\'e}fan J. and Gommers, Ralf and Virtanen, Pauli and Cournapeau, David and Wieser, Eric and Taylor, Julian and Berg, Sebastian and Smith, Nathaniel J. and Kern, Robert and Picus, Matti and Hoyer, Stephan and van Kerkwijk, Marten H. and Brett, Matthew and Haldane, Allan and del R{\'i}o, Jaime Fern{\'a}ndez and Wiebe, Mark and Peterson, Pearu and G{\'e}rard-Marchant, Pierre and Sheppard, Kevin and Reddy, Tyler and Weckesser, Warren and Abbasi, Hameer and Gohlke, Christoph and Oliphant, Travis E.},
  title   = {Array programming with {NumPy}},
  journal = {Nature},
  year    = {2020},
  volume  = {585},
  pages   = {357--362},
  doi     = {10.1038/s41586-020-2649-2}
}

@article{mpi4py,
  author  = {Dalcin, Lisandro and Fang, Yao-Lung L.},
  title   = {mpi4py: Status Update After 12 Years of Development},
  journal = {Computing in Science \& Engineering},
  year    = {2021},
  volume  = {23},
  number  = {4},
  pages   = {47--54},
  doi     = {10.1109/MCSE.2021.3083216}
}

@misc{cuda,
  author       = {{NVIDIA}},
  title        = {{CUDA} Toolkit},
  year         = {2024},
  howpublished = {\url{https://developer.nvidia.com/cuda-toolkit}},
  note         = {Version XX.X}
}

@article{matplotlib,
  author  = {Hunter, J. D.},
  title   = {Matplotlib: A 2D Graphics Environment},
  journal = {Computing in Science \& Engineering},
  year    = {2007},
  volume  = {9},
  number  = {3},
  pages   = {90--95},
  doi     = {10.1109/MCSE.2007.55}
}

@article{scipy,
  author  = {Virtanen, Pauli and Gommers, Ralf and Oliphant, Travis E. and Haberland, Matt and Reddy, Tyler and Cournapeau, David and Burovski, Evgeni and Peterson, Pearu and Weckesser, Warren and Bright, Jonathan and van der Walt, St{\'e}fan J. and Brett, Matthew and Wilson, Joshua and Millman, K. Jarrod and Mayorov, Nikolay and Nelson, Andrew R. J. and Jones, Eric and Kern, Robert and Larson, Eric and Carey, C. J. and Polat, {\.I}lhan and Feng, Yu and Moore, Eric W. and VanderPlas, Jake and Laxalde, Denis and Perktold, Josef and Cimrman, Robert and Henriksen, Ian and Quintero, E. A. and Harris, Charles R. and Archibald, Anne M. and Ribeiro, Ant{\^o}nio H. and Pedregosa, Fabian and van Mulbregt, Paul and {SciPy 1.0 Contributors}},
  title   = {{SciPy} 1.0: Fundamental Algorithms for Scientific Computing in {Python}},
  journal = {Nature Methods},
  year    = {2020},
  volume  = {17},
  pages   = {261--272},
  doi     = {10.1038/s41592-019-0686-2}
}

@inproceedings{numba,
  author    = {Lam, Siu Kwan and Pitrou, Antoine and Seibert, Stanley},
  title     = {Numba: A {LLVM}-Based {Python} {JIT} Compiler},
  booktitle = {Proceedings of the Second Workshop on the LLVM Compiler Infrastructure in HPC},
  series    = {LLVM '15},
  year      = {2015},
  pages     = {7:1--7:6},
  doi       = {10.1145/2833157.2833162}
}

@article{cython,
  author  = {Behnel, Stefan and Bradshaw, Robert and Citro, Craig and Dalcin, Lisandro and Seljebotn, Dag Sverre and Smith, Kurt},
  title   = {Cython: The Best of Both Worlds},
  journal = {Computing in Science \& Engineering},
  year    = {2011},
  volume  = {13},
  number  = {2},
  pages   = {31--39},
  doi     = {10.1109/MCSE.2010.118}
}

@article{openmp,
  author  = {Dagum, Leonardo and Menon, Ramesh},
  title   = {{OpenMP}: An Industry Standard {API} for Shared-Memory Programming},
  journal = {IEEE Computational Science and Engineering},
  year    = {1998},
  volume  = {5},
  number  = {1},
  pages   = {46--55},
  doi     = {10.1109/99.660313}
}

@manual{mpi,
  author       = {{Message Passing Interface Forum}},
  title        = {{MPI}: A Message-Passing Interface Standard, Version 4.1},
  year         = {2023},
  howpublished = {\url{https://www.mpi-forum.org/docs/}}
}

@software{Bambic2026_HAMR_Visualization,
  author    = {Bambic, Christopher J. and Liska, Matthew},
  title     = {{HAMR\_Visualization}},
  year      = 2026,
  month     = dec,
  publisher = {Zenodo},
  version   = {v1.0},
  doi       = {10.5281/zenodo.24816398},
  url       = {https://doi.org/10.5281/zenodo.24816398}
}
\bibliographystyle{aasjournalv7}

\end{document}